\documentclass[12pt,a4paper]{article}
\usepackage[utf8]{inputenc}
\usepackage{graphicx}
\usepackage{authblk}
\usepackage{lmodern}
\usepackage{microtype}
\usepackage[a4paper,margin=2.45cm]{geometry}
\usepackage{amsmath,amssymb,bm}
\usepackage{booktabs}
\usepackage{xcolor}
\usepackage{cite}
\usepackage[colorlinks=true,linkcolor=red,citecolor=blue]{hyperref}
\newcommand{\dd}{\mathrm{d}}

\begin{document}
\title{Scalar Contributions and Angular Asymmetries in
$D^+\to K^-\pi^+\ell^+\nu_\ell$ Decays}
\author{Jia Cui}
\author{Zhi-Tian Zou}
\author{Zhou Rui}
\author{Ying Li\footnote{Email: liying@ytu.edu.cn}}
\affil{\it Department of Physics, Yantai University, Yantai264005, China}
\maketitle

\begin{abstract}
We derive the five-dimensional decay distribution for $D^+\to K^-\pi^+\ell^+\nu_\ell$ ($\ell=e,\mu$), including the charged-lepton mass, timelike helicity amplitudes, and interference between the $K\pi$ $S$ and $P$ waves. With the integrated electron partial-wave rates fixed to BESIII data, the $S$ wave accounts for $60\%$--$76\%$ of the electron rate in $0.65<m_{K\pi}<0.75\,\mathrm{GeV}$ across the models considered. The kaon forward--backward asymmetry probes the real part of the $S$--$P$ interference as a function of $m_{K\pi}$. In the same mass window, varying the $q^2$ dependence of the scalar timelike form factor changes the muon forward--backward asymmetry from $10.16\%$ to $10.78\%$ in the baseline model. Keeping the timelike form factor at the latter choice and using a LASS-based scalar line shape raises the asymmetry by a further $2.08$ percentage points. At fixed $q^2$ and $m_{K\pi}$, the forward--backward asymmetry and second Legendre moment of the pure $S$-wave muon distribution determine the real part and modulus of the timelike-to-longitudinal amplitude ratio $S_t/S_0$. A common scalar line shape and normalization cancel in these moments.
\end{abstract}

\section{Introduction} \label{sec:introduction}
Measurements of $D\to K\ell\nu$ and lattice-QCD calculations constrain the $c\to s$ form factors used in determinations of $|V_{cs}|$ and tests of lepton-flavor universality (LFU)
\cite{HPQCD2010,BESIII2024DK,FLAG2024,PDG2026}. The four-body decay
\begin{equation}
D^+(p_D)\to K^-(p_K)\,\pi^+(p_\pi)\, \ell^+(p_\ell)\,\nu_\ell(p_\nu), \qquad \ell=e,\mu, \label{eq:decay}
\end{equation}
also resolves the partial waves of the two-hadron final state. Its distribution depends on $q^2=(p_\ell+p_\nu)^2$, $s=(p_K+p_\pi)^2$, and three decay angles.

The $K\pi$ spectrum near $0.9\ {\rm GeV}$ is dominated by the $P$-wave $\bar K^{*0}(892)$ resonance. Its contribution is commonly described through the $D\to K^*$ form factors and the subsequent $K^*\to K\pi$ decay \cite{KornerSchuler1990,Kopp1990}. The same final state contains an isospin-$1/2$ $S$ wave, whose low-energy dynamics are associated with $K\pi$ rescattering and the broad $K_0^*(700)$ pole, denoted here by $\kappa$ \cite{DescotesGenon2006, PDG2026, PelaezRodas2022}. The overlap of the two partial waves produces mass-dependent angular distributions. In particular, their interference is linear in the scalar amplitude, whereas the separate scalar rate is quadratic in it. Angular observables thus provide information on the scalar production strength and relative phase in addition to that contained in the invariant-mass spectrum.

Evidence for this interference was established by FOCUS in $D^+\to K^-\pi^+\mu^+\nu_\mu$ \cite{FOCUS2002}. CLEO-c subsequently studied the helicity form factors and the spin-zero contribution \cite{CLEO2006, CLEO2010}. BaBar measured an $S$-wave fraction of $(5.79\pm0.16\pm0.15)\%$ and its phase variation with $m_{K\pi}$ \cite{BABAR2011}, while BESIII obtained $(6.05\pm0.22\pm0.18)\%$ in $D^+\to K^-\pi^+e^+\nu_e$ \cite{BESIII2016}. BESIII also measured $S$-wave fractions of $(5.76\pm0.35\pm0.29)\%$ in $D^0\to K^-\pi^0\mu^+\nu_\mu$ and $(5.87\pm0.32\pm0.16)\%$ in $D^0\to\bar K^0\pi^-e^+\nu_e$ \cite{BESIII2025DzeroKPi0Mu, BESIII2025DzeroK0PiE}. The $\bar K^0\pi^-$ muon mode provided additional form-factor and LFU measurements, and the $D^+\to K_S^0\pi^0\ell^+\nu_\ell$ analysis reported $q^2$-binned angular observables in both lepton modes \cite{BESIII2025DzeroK0PiMu, BESIII2025Dplus}. Subsequent $D^0$ analyses of the $\bar K^0\pi^-$ and $K^-\pi^0$ final states measured the mass dependence of the $S$-wave phase and observed a small $K_2^*(1430)^-$ $D$-wave contribution \cite{BESIII2026Dzero, BESIII2026KPi0}.

Theoretical descriptions of the $K\pi$ system incorporate scattering information through dispersive and coupled-channel methods \cite{Buttiker2004, JaminOllerPich2002, JaminOllerPich2006, PelaezRodas2022}. Lattice studies have determined the $K^*(892)$ pole at physical quark masses \cite{BoyleEtAl2025Vector, LiEtAl2026Kstar}. A Roy--Steiner analysis has also constrained the $\kappa$ pole using lattice data at $m_\pi=391\ {\rm MeV}$ \cite{CaoEtAl2025PiK}. A partial-wave framework for semileptonic transitions to $K\pi$ was developed by Mei{\ss}ner and Wang \cite{DoeringMeissnerWang2013, MeissnerWang2014}. In this formulation, two-hadron form factors describe the weak production amplitude and its dependence on $q^2$ and $s$, while the angular distribution retains the interference between partial waves. For charm decays, this description requires $D\to K\pi$ production inputs. Resonance parametrizations provide a connection to single-meson transition form factors and allow their contributions to be evaluated over the four-body phase space. Such cascades have been used to study LFU and angular distributions in $D\to K\pi\ell\nu$ \cite{HuangXu2024}. A phenomenological analysis of $D\to K\pi\ell\nu$ using a $\kappa$ contribution has also provided scalar normalization inputs for different quark assignments \cite{WangFanHaoHsiao2026,HsiaoEtAl2024}. Recent studies of the electron channel have extracted an effective $D\to\kappa$ normalization in a resonance model \cite{WangFanHaoHsiao2026} and examined the effect of a crossed-channel $D^*$ pole on the fitted rate \cite{GutierrezLopez2026}.

Here we use covariant light-front $D\to K^*(892)$ form factors and compare two literature scalar normalizations with a benchmark fixed by the BESIII electron partial-wave rates \cite{Verma2012,WangFanHaoHsiao2026,HsiaoEtAl2024,BESIII2016}. We examine how the low-mass scalar fraction and kaon asymmetry depend on the scalar line shape and the $P$-wave tail. For the muon mode, we study the $q^2$-binned lepton asymmetry and identify two pure-$S$-wave angular moments that constrain the ratio of timelike to longitudinal amplitudes.

\section{Form factors and benchmark semileptonic modes}\label{sec:formfactors}
We first specify the kinematics and helicity conventions for the single-meson modes $D\to K\ell\nu$, $D\to\kappa\ell\nu$, and $D\to K^*(892)\ell\nu$.\footnote{Unless otherwise specified, we use $D=D^+$, $K=\bar K^0$, $\kappa=\bar\kappa^0$, and $K^*=\bar K^{*0}(892)$.} The auxiliary stable $\kappa$ state defines the form factors for the weak $0^-\to0^+$ transition, and the on-shell $K^*(892)$ mode provides a benchmark for the $K\pi$ $P$ wave. We then relate the $D\to\kappa$ and $D\to K^*$ form factors to the finite-width $K\pi$ $S$- and $P$-wave amplitudes used in the five-dimensional decay distribution.

\subsection{Conventions and kinematics} \label{subsec:conventions}
In the SM, the weak decay amplitude for $D\to X_s\ell^{+}\nu_{\ell}$ is given by
\begin{align}
\mathcal M &=
\frac{G_F V_{cs}}{\sqrt{2}}
[\bar u(p_\nu)\gamma_\mu(1-\gamma_5)v(p_\ell)]
\langle X_s(k)|\bar s\gamma^\mu(1-\gamma_5)c|D(p)\rangle,
\label{eq:weak-amplitude}
\end{align}
where $X_s$ denotes the strange hadronic final state. For a hadronic final state of mass $m_X$, we define the momentum transfer as $q=p-k=p_\ell+p_\nu$, with the kinematic range $m_\ell^2\leq q^2\leq(m_D-m_X)^2$. The magnitude of the three-momentum of $X_s$ in the $D$-meson rest frame is
\begin{align}
|\bm k|=\frac{\sqrt{\lambda_X(q^2)}}{2m_D},
\label{eq:momentum}
\end{align}
where $\lambda_X(q^2)=\lambda(m_D^2,m_X^2,q^2)$ and $\lambda(a,b,c)=a^2+b^2+c^2-2ab-2ac-2bc$ is the Källén function.  For the charged $K\pi$ channel, we use $P=p_K+p_\pi$, $s=P^2$, $q=p-P$, and $\lambda_D(q^2,s)=\lambda(m_D^2,s,q^2)$. In the two-hadron kinematics, $m_K$ and $m_\pi$ denote the charged masses. The allowed region is
\begin{align}
(m_K+m_\pi)^2&\leq s\leq(m_D-m_\ell)^2,\qquad
m_\ell^2\leq q^2\leq(m_D-\sqrt{s})^2.
\label{eq:two-hadron-kinematics}
\end{align}

After integration over the lepton angle, the differential decay rates for all single-meson benchmark channels treated as stable in this section can be expressed in the common form
\begin{align}
\frac{\dd\Gamma_X}{\dd q^2}
&=\frac{G_F^2|V_{cs}|^2\sqrt{\lambda_X(q^2)}\,q^2}
{192\pi^3m_D^3} \left(1-\frac{m_\ell^2}{q^2}\right)^2
\left[ \left(
1+\frac{m_\ell^2}{2q^2}
\right)\sum_{\lambda=\pm,0}|H_\lambda^X|^2
+\frac{3m_\ell^2}{2q^2}|H_t^X|^2
\right].
\label{eq:one-meson-rate}
\end{align}
For a spin-zero final state, $H_\pm^X=0$.

\subsection{\texorpdfstring{The pseudoscalar channel \boldmath{$D\to K$}}{The pseudoscalar channel D to K}} \label{subsec:DtoK}
The hadronic matrix element for $D\to K$ can be parametrized in terms of the vector and scalar form factors as
\begin{align}
\langle K(k)|\bar s\gamma^\mu(1-\gamma_5)c|D(p)\rangle
=f_+^{DK}(q^2) \left[(p+k)^\mu-\frac{m_D^2-m_K^2}{q^2}q^\mu \right]
+f_0^{DK}(q^2) \frac{m_D^2-m_K^2}{q^2}q^\mu. \label{eq:DtoK-ff}
\end{align}
The absence of a kinematic singularity at $q^2=0$ imposes the exact constraint $f_+^{DK}(0)=f_0^{DK}(0)$.

Applying the quark equations of motion to Eq.~\eqref{eq:DtoK-ff} yields the scalar-current relation
\begin{align}
\langle K(k)|\bar s c|D(p)\rangle
=\frac{m_D^2-m_K^2}{m_c-m_s}f_0^{DK}(q^2).\label{eq:scalar-WI}
\end{align}
The quark masses and scalar density are understood to be renormalized consistently in the same scheme and at the same scale. This identity is particularly useful for lattice-QCD determinations of the scalar form factor \cite{HPQCD2010, FermilabMILC2023}.

In the virtual-$W$ helicity basis, the two nonvanishing amplitudes correspond to the longitudinal ($\lambda_W=0$) and timelike ($\lambda_W=t$) components:
\begin{align}
H_0^{DK}(q^2)=\frac{\sqrt{\lambda_K(q^2)}}{\sqrt{q^2}}f_+^{DK}(q^2), \quad \quad
H_t^{DK}(q^2)=\frac{m_D^2-m_K^2}{\sqrt{q^2}}f_0^{DK}(q^2).
\label{eq:DtoK-helicity}
\end{align}
The electron spectrum is governed by $f_+^{DK}$ to a good approximation. In the muon spectrum, $f_0^{DK}$ enters with a weight proportional to $m_\mu^2/q^2$. Lattice-QCD results for both form factors are available over the full kinematic range \cite{FermilabMILC2023}.

\subsection{\texorpdfstring{The scalar channel \boldmath{$D\to\kappa$}}{The scalar channel D to kappa}} \label{subsec:DtoKappa}
We define the $D\to\kappa$ form factors for an auxiliary state with $J^P=0^+$ and fixed mass $m_\kappa$. Parity allows only the axial-current matrix element for this transition,
\begin{align}
\langle\kappa(k)|\bar s\gamma^\mu c|D(p)\rangle
={}&0,
\label{eq:DtoKappa-vector}\\
\langle\kappa(k)|\bar s\gamma^\mu\gamma_5 c|D(p)\rangle
={}&
-i\,F_1^{D\kappa}(q^2)
\left[
(p+k)^\mu
-\frac{m_D^2-m_\kappa^2}{q^2}q^\mu
\right]
\nonumber\\
&\quad
-i\,F_0^{D\kappa}(q^2)
\frac{m_D^2-m_\kappa^2}{q^2}q^\mu .
\label{eq:DtoKappa-ff}
\end{align}
The phase convention in Eq.~\eqref{eq:DtoKappa-ff} gives a common factor $+i$ in the $V-A$ matrix element. This factor is absorbed into the relative production phase when the two partial waves are combined.

The same matrix element may alternatively be written in the basis
\begin{equation}
\langle\kappa|\bar s\gamma^\mu\gamma_5 c|D\rangle
=-i\left[f_+^{D\kappa}(q^2)(p+k)^\mu
+f_-^{D\kappa}(q^2)q^\mu
\right],\label{eq:DtoKappa-fpm}
\end{equation}
with the two sets of form factors related by
\begin{align}
F_1^{D\kappa}(q^2)=f_+^{D\kappa}(q^2), 	\quad
F_0^{D\kappa}(q^2)=f_+^{D\kappa}(q^2)+\frac{q^2}{m_D^2-m_\kappa^2}
f_-^{D\kappa}(q^2).\label{eq:DtoKappa-bases}
\end{align}
Regularity at $q^2=0$ requires the kinematic relation $F_1^{D\kappa}(0)=F_0^{D\kappa}(0)$.
Using the equations of motion, we obtain
\begin{equation}
\langle\kappa|\bar s\gamma_5 c|D\rangle= i\frac{m_D^2-m_\kappa^2}{m_c+m_s}F_0^{D\kappa}(q^2).
\label{eq:DtoKappa-axial-WI}
\end{equation}


Removing the common phase $i$ from the full-current matrix element, the two nonzero reduced helicity amplitudes are
\begin{align}
 \widehat H_0^{D\kappa}(q^2)
 =\frac{\sqrt{\lambda_\kappa(q^2)}}{\sqrt{q^2}}
 F_1^{D\kappa}(q^2),\quad \quad
 \widehat H_t^{D\kappa}(q^2)
 =\frac{m_D^2-m_\kappa^2}{\sqrt{q^2}}
 F_0^{D\kappa}(q^2).
 \label{eq:DtoKappa-helicity}
\end{align}
The scalar spectrum follows by using these two helicities in Eq.~\eqref{eq:one-meson-rate}.

In the massless-electron limit, the $D\to\kappa$ spectrum is determined by $F_1^{D\kappa}$. In the muon mode, $F_0^{D\kappa}$ also contributes through the timelike amplitude, with a weight proportional to $m_\mu^2/q^2$. Two-body $D$-to-scalar form factors have been studied using QCD sum rules \cite{DoschEtAl2002}. An effective $D\to\kappa$ normalization was obtained in a phenomenological analysis of $D^+\to K^-\pi^+e^+\nu_e$ \cite{WangFanHaoHsiao2026}.

The physical $K\pi$ $S$ wave is described by the two-hadron form factors $\mathcal F_{0,1}(q^2,s)$ introduced in Sec.~\ref{subsec:physical-S}.

\subsection{\texorpdfstring{The vector channel \boldmath{$D\to K^*(892)$}}{The vector channel D to K*(892)}}
\label{subsec:DtoKstar}
For the on-shell transition, let $K^*(k,\varepsilon)$ abbreviate the on-shell $\bar K^{*0}(892)$ state, with $\varepsilon^*\!\cdot k=0$. The vector and axial-vector form factors are defined by \cite{KornerSchuler1990,Kopp1990,FajferKamenik2006}
\begin{align}
 \langle K^*(k,\varepsilon)|\bar s\gamma^\mu c|D(p)\rangle
 ={}&\frac{2iV(q^2)}{m_D+m_{K^*}}
 \epsilon^{\mu\nu\rho\sigma}\varepsilon^*_{\nu}p_{\rho}k_{\sigma},
 \label{eq:DtoKstar-vector}\\
 \langle K^*(k,\varepsilon)|\bar s\gamma^\mu\gamma_5c|D(p)\rangle
 ={}&2m_{K^*}A_0(q^2)\frac{\varepsilon^*\!\cdot q}{q^2}q^\mu
 +(m_D+m_{K^*})A_1(q^2)
 \left(\varepsilon^{*\mu}-\frac{\varepsilon^*\!\cdot q}{q^2}q^\mu\right)
 \nonumber\\
 &-A_2(q^2)\frac{\varepsilon^*\!\cdot q}{m_D+m_{K^*}}
 \left[(p+k)^\mu-\frac{m_D^2-m_{K^*}^2}{q^2}q^\mu\right],
 \label{eq:DtoKstar-axial}
\end{align}
and the four independent form factors are $V,A_0,A_1,A_2$. In addition, we define 
\begin{equation}
 A_3(q^2)=\frac{m_D+m_{K^*}}{2m_{K^*}}A_1(q^2)
 -\frac{m_D-m_{K^*}}{2m_{K^*}}A_2(q^2),
 \label{eq:A3-def}
\end{equation}
Regularity at $q^2=0$ requires $A_0(0)=A_3(0)$.

In the helicity convention implied by Eqs.~\eqref{eq:DtoKstar-vector} and
\eqref{eq:DtoKstar-axial}, the amplitudes are
\begin{align}
 H_\pm(q^2)={}&(m_D+m_{K^*})A_1(q^2)
 \mp\frac{\sqrt{\lambda_{K^*}(q^2)}}{m_D+m_{K^*}}V(q^2),
 \label{eq:Hpm}\\
 H_0(q^2)={}&\frac{1}{2m_{K^*}\sqrt{q^2}}
 \left[(m_D^2-m_{K^*}^2-q^2)(m_D+m_{K^*})A_1(q^2)
 -\frac{\lambda_{K^*}(q^2)}{m_D+m_{K^*}}A_2(q^2)\right],
 \label{eq:H0}\\
 H_t(q^2)={}&\frac{\sqrt{\lambda_{K^*}(q^2)}}{\sqrt{q^2}}A_0(q^2).
 \label{eq:Ht}
\end{align}
All four helicities contribute to the vector spectrum in Eq.~\eqref{eq:one-meson-rate}.

We define the longitudinal fraction at fixed $q^2$ as
\begin{equation}
 F_L(q^2)=
 \frac{(2q^2+m_\ell^2)|H_0|^2
 +3m_\ell^2|H_t|^2}
 {(2q^2+m_\ell^2)(|H_+|^2+|H_-|^2+|H_0|^2)
 +3m_\ell^2|H_t|^2},
 \label{eq:FL}
\end{equation}
where the timelike term is assigned to the longitudinal sector.  For a massless lepton, $H_t$ drops out.  At zero recoil, $q^2=(m_D-m_{K^*})^2$ and $\lambda_{K^*}=0$, so that
\begin{equation}
 H_+=H_-=H_0=(m_D+m_{K^*})A_1,
 \qquad H_t=0.
 \label{eq:zero-recoil-check}
\end{equation}

At large recoil the transverse difference $H_--H_+$ is proportional to $V$, while $H_0$ probes a correlated combination of $A_1$ and $A_2$.  Experiments therefore often quote
\begin{equation}
 r_V=\frac{V(0)}{A_1(0)},\qquad
 r_2=\frac{A_2(0)}{A_1(0)},
 \label{eq:rv-r2}
\end{equation}
in addition to the normalization $A_1(0)$
\cite{BABAR2011,BESIII2016,BESIII2025Dplus,BESIII2026Dzero}. BaBar obtained $r_V=1.46\pm0.02\pm0.03$ and $r_2=0.80\pm0.02\pm0.02$ in the charged $K^-\pi^+e^+\nu_e$ mode \cite{BABAR2011}. The BESIII $D^+\to K_S^0\pi^0\ell^+\nu_\ell$ analysis finds $r_V=1.42\pm0.03\pm0.02$ and $r_2=0.75\pm0.03\pm0.01$ \cite{BESIII2025Dplus}. These ratios are extracted using the respective $K\pi$ amplitude models.

\subsection{\texorpdfstring{Connection to the physical \boldmath{$K\pi$} $P$ wave}{Connection to the physical K-pi P wave}}

For a $P$-wave $K\pi$ system with invariant mass $\sqrt{s}$, we introduce a polarization vector $\varepsilon$ satisfying $\varepsilon\cdot P=0$,  where $P=p_K+p_\pi$. The production currents follow from the on-shell
decomposition by the replacements
\begin{equation}
(k,m_{K^*},F(q^2))
\longrightarrow
(P,\sqrt{s},F(q^2,s)),
\qquad
F\in\{V,A_0,A_1,A_2\},
\label{eq:P-running-mass}
\end{equation}
in Eqs.~\eqref{eq:DtoKstar-vector}--\eqref{eq:DtoKstar-axial}. The production helicity amplitudes $h_{\pm,0,t}(q^2,s)$ are defined analogously through the same replacements in Eqs.~\eqref{eq:Hpm}--\eqref{eq:Ht}; in particular, $h_t$ depends only on $A_0$. These replacements define a resonance-based parametrization of the weak production currents, with the dependence of the form factors on $q^2$ and $s$ specified separately.

Within the isobar description, the reduced $P$-wave amplitudes
entering the five-dimensional decay distribution in
Sec.~\ref{sec:fivefold} are
\begin{equation}
P_\lambda(q^2,s) =
C_P(s)\,h_\lambda(q^2,s),
\qquad
\lambda=\pm,0,t,
\label{eq:P-reduced-amplitudes}
\end{equation}
where $h_\lambda(q^2,s)$ are the production amplitudes
defined above and
\begin{equation}
C_P(s) =\frac{g_{K^*K\pi}F_P(s)} {m_{K^*}^2-s-i m_{K^*}\Gamma_{K^*}(s)}
\label{eq:P-lineshape-factor}
\end{equation}
describes the $K^*(892)$ resonance and its decay to $K\pi$.

We adopt the strong vertex
\begin{equation}
\mathcal M(K^*\to K\pi)=g_{K^*K\pi}\,
\varepsilon\cdot(p_K-p_\pi),\label{eq:P-strong-vertex}
\end{equation}
with  $g_{K^*K\pi}$ fixed by the adopted $\bar K^{*0}\to K^-\pi^+$ partial width. This convention already includes the charged-channel normalization, so no additional isospin factor is applied to the four-body rate. The breakup momentum in the $K\pi$ rest frame is 
\begin{equation}
p(s)=\frac{\sqrt{[s-(m_K+m_\pi)^2][s-(m_K-m_\pi)^2]}}{2\sqrt{s}},\qquad
p_0=p(m_{K^*}^2),
\label{eq:P-breakup-momentum}
\end{equation}
evaluated only in the physical region $s\geq(m_K+m_\pi)^2$. Since $\varepsilon\cdot P=0$, we have $\varepsilon\cdot(p_K-p_\pi)=2\varepsilon\cdot p_K$. Removing the spin-one angular dependence gives
\begin{equation}
F_P(s)=2p(s), \label{eq:P-vertex-factor}
\end{equation}
up to an overall sign absorbed into the partial-wave phase.

We use the running width of Ref.~\cite{WangFanHaoHsiao2026},
\begin{equation}
\Gamma_{K^*}(s) =
\Gamma_{K^*}^{0}
\left[\frac{p(s)}{p_0}\right]^3
\frac{m_{K^*}}{\sqrt{s}}\,B^2(s),
\qquad
\Gamma_{K^*}^{0}
\equiv\Gamma_{K^*}(m_{K^*}^2),
\label{eq:theory-P-width}
\end{equation}
with the normalized Blatt--Weisskopf factor
\begin{equation}
B(s)= \frac{X_1(p(s))}{X_1(p_0)}=\sqrt{\frac{1+r_{\rm BW}^2p_0^2}{1+r_{\rm BW}^2p^2(s)}},
\qquad
X_1(p)=\frac{1}{\sqrt{1+r_{\rm BW}^2p^2}}.
\label{eq:P-barrier-factor}
\end{equation}
In the baseline model, $B(s)$ enters only the running width, and the
vertex factor is $F_P(s)=2p(s)$. The numerical inputs are given in
Sec.~\ref{subsec:finite-width-model}.


In the narrow-width approximation (NWA), the resonant contribution satisfies
\begin{align}
\Gamma[D^+\to(K^-\pi^+)_P\ell^+\nu_\ell]_{\bar K^{*0}}\xrightarrow{\mathrm{NWA}}
\Gamma(D^+\to\bar K^{*0}\ell^+\nu_\ell)\,
\mathcal B(\bar K^{*0}\to K^-\pi^+),\label{eq:NWA-rate}
\end{align}
where $\mathcal B(\bar K^{*0}\to K^-\pi^+)=2/3$ in the isospin limit.

\subsection{\texorpdfstring{Connection to the physical
\boldmath{$K\pi$} $S$ wave}{Connection to the physical K-pi S wave}}
\label{subsec:physical-S}
The $K_0^*(700)$ appears as a broad resonance pole in the $I=1/2$ $K\pi$ $S$ wave \cite{DescotesGenon2006,PelaezRodas2022}. To describe the physical $D\to(K\pi)_S\ell\nu_\ell$ decay,  we define the two-hadron form factors for the physical charged $K^-\pi^+$ out state, projected onto the $S$ wave. Its production amplitude has $I=1/2$ in the isospin limit.  Following Ref.~\cite{MeissnerWang2014}, the axial-current matrix element is parametrized as
\begin{align}
&\langle[K(p_K)\pi(p_\pi)]_S,\mathrm{out}|
\bar s\gamma^\mu\gamma_5c|D(p)\rangle
\nonumber\\
&\quad=
-\frac{i}{\sqrt{s}}
\bigg\{
\mathcal F_1(q^2,s)
\left[(p+P)^\mu-\frac{m_D^2-s}{q^2}q^\mu\right]
+
\mathcal F_0(q^2,s)
\frac{m_D^2-s}{q^2}q^\mu
\bigg\}.
\label{eq:DtoKpiS-ff}
\end{align}
Regularity of the matrix element at $q^2=0$ requires
$\mathcal F_0(0,s)=\mathcal F_1(0,s)$ at fixed $s$.

The form factors $\mathcal F_{0,1}$ are dimensionless, and the vector-current matrix element vanishes by parity.

We model the $S$-wave contribution through the $\kappa\equiv K_0^*(700)$ resonance, using the auxiliary $D\to\kappa$ form factors introduced above:
\begin{equation}
\mathcal F_i^{\rm res}(q^2,s)=\frac{\sqrt{s}\,g_S e^{i\delta}}{D_S(s)}
F_i^{D\kappa}(q^2),
\qquad i=0,1.
\label{eq:kappa-cascade-matching}
\end{equation}
Here $D_S(s)=m_S^2-s-i m_S\Gamma_S(s)$ is the Breit--Wigner denominator, and $g_S$ is the  $\kappa\to K^-\pi^+$ coupling fixed by the adopted charged partial width. The phase $\delta$ denotes the relative production phase with respect to the $P$ wave, with fixed state and current phases absorbed into its definition. The factor $\sqrt{s}$ follows from the normalization in Eq.~\eqref{eq:DtoKpiS-ff}; the charged-channel normalization is already included in $g_S$. This parametrization combines the weak $q^2$ dependence with the finite-width resonance dependence on $s$.

After removing the common factor $i$ from the $J^\mu=V^\mu-A^\mu$ matrix element, the nonvanishing reduced helicity amplitudes are
\begin{align}
\widehat{\mathcal H}_0^S(q^2,s)
&=
\frac{\sqrt{\lambda_D(q^2,s)}}{\sqrt{s q^2}}\,
\mathcal F_1(q^2,s),
\nonumber\\
\widehat{\mathcal H}_t^S(q^2,s)
&=
\frac{m_D^2-s}{\sqrt{s q^2}}\,
\mathcal F_0(q^2,s).
\label{eq:DtoKpiS-helicity}
\end{align}
The scalar amplitudes entering the five-dimensional distribution in Sec.~\ref{sec:fivefold} are 
\begin{equation}
S_0=\widehat{\mathcal H}_0^S,\qquad
S_t=\widehat{\mathcal H}_t^S,\qquad
S_\pm=0.
\label{eq:S-reduced-identification}
\end{equation}
With Eq.~\eqref{eq:kappa-cascade-matching}, these become
\begin{align}
S_0(q^2,s)&=
\frac{g_S e^{i\delta}}{m_S^2-s-i m_S\Gamma_S(s)}
\frac{\sqrt{\lambda_D(q^2,s)}}{\sqrt{q^2}}\,
F_1^{D\kappa}(q^2),
\nonumber\\
S_t(q^2,s)&=
\frac{g_S e^{i\delta}}{m_S^2-s-i m_S\Gamma_S(s)}
\frac{m_D^2-s}{\sqrt{q^2}}\,
F_0^{D\kappa}(q^2),
\end{align}
with the relative $S$--$P$ phase retained in the interference terms.

\section{Five-dimensional decay distribution}
\label{sec:fivefold}

\subsection{Kinematics and angular conventions}
\label{subsec:fivefold-kinematics}
\begin{figure}[htbp]
\centering
\includegraphics[width=0.8\textwidth]{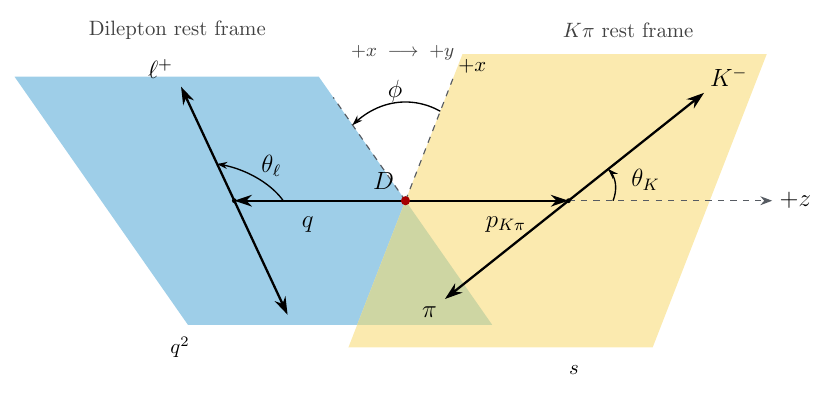}
\caption{Angular conventions for $D^+\to K^-\pi^+\ell^+\nu_\ell$.}
\label{fig:decay-angle}
\end{figure}

In the $D$ rest frame, we take the $+z$ axis along the $K\pi$ momentum. We obtain the $K\pi$ and dilepton rest frames by boosts along the $z$ axis, keeping the spatial axes fixed. The polar angles $\theta_K$ and $\theta_\ell$ are measured from $+z$ to the $K^-$ momentum in the $K\pi$ rest frame and to the $\ell^+$ momentum in the dilepton rest frame, respectively. We orient $+x$ along the transverse component of the kaon momentum and define $\widehat{\bm y}=\widehat{\bm z}\times\widehat{\bm x}$. The azimuthal angle $\phi$ is measured from $+x$ toward $+y$ to the transverse projection of the $\ell^+$ momentum in the dilepton rest frame. Figure~\ref{fig:decay-angle} shows these conventions. We use the variables
\begin{equation}
(q^2,s,c_\ell,c_K,\phi),
\qquad
c_\ell=\cos\theta_\ell,\qquad
c_K=\cos\theta_K,
\label{eq:fivefold-variables}
\end{equation}
with $-1\leq c_\ell,c_K\leq1$ and $0\leq\phi<2\pi$. The allowed ranges of $q^2$ and $s$ are given in Eq.~\eqref{eq:two-hadron-kinematics}.

Writing $Q=\sqrt{q^2}$ and neglecting the neutrino mass, the two-body momentum magnitudes are
\begin{equation}
p_D^{(2)}=\frac{\sqrt{\lambda_D(q^2,s)}}{2m_D},
\qquad
p_K^{(2)}=p(s),
\qquad
p_\ell^{(2)}=\frac{q^2-m_\ell^2}{2Q}\equiv a,
\label{eq:fivefold-momenta}
\end{equation}
in the $D$, $K\pi$, and dilepton rest frames, respectively, with $p(s)$ defined in Eq.~\eqref{eq:P-breakup-momentum}. In the dilepton rest frame, the lepton four-momenta are
\begin{align}
p_\ell^\mu&=(E_\ell,a\widehat{\bm n}),
&
p_\nu^\mu&=(a,-a\widehat{\bm n}),
\nonumber\\
E_\ell&=\frac{q^2+m_\ell^2}{2Q},
&
\widehat{\bm n}
&=(\sin\theta_\ell\cos\phi,\,
   \sin\theta_\ell\sin\phi,\,
   \cos\theta_\ell).
\label{eq:q-rest-leptons}
\end{align}

\subsection{Leptonic tensor and helicity basis}
\label{subsec:leptonic-helicity}
For the charged-antilepton current $j_\ell^\mu=\bar u(p_\nu)\gamma^\mu(1-\gamma_5)v(p_\ell)$, the spin-summed leptonic tensor is
\begin{equation}
L^{\mu\nu}
\equiv\sum_{\rm spins}j_\ell^\mu j_\ell^{\nu *}=
8\left[
p_\nu^\mu p_\ell^\nu+p_\nu^\nu p_\ell^\mu
-g^{\mu\nu}(p_\nu\cdot p_\ell)
-i\epsilon^{\mu\nu\alpha\beta}
p_{\nu\alpha}p_{\ell\beta}
\right],
\label{eq:massive-leptonic-tensor}
\end{equation}
with $g^{\mu\nu}=\operatorname{diag}(1,-1,-1,-1)$,
$\epsilon^{0123}=+1$, and $\gamma_5=i\gamma^0\gamma^1\gamma^2\gamma^3$.

Let $H_\mu$ denote the full hadronic current for the physical $K^-\pi^+$ final state. In the dilepton rest frame, we write its covariant components as $H_\mu=(H_t,H_x,H_y,H_z)$ and define
\begin{equation}
\mathcal H_t=H_t,\qquad
\mathcal H_0=H_z,\qquad
\mathcal H_\pm=\frac{\mp H_x-iH_y}{\sqrt{2}},
\label{eq:closed-helicity-convention}
\end{equation}
where $\mathcal H_t$ and $\mathcal H_0$ are the timelike and longitudinal components, respectively. These conventions are used for both partial waves.

The angular dependence of the contraction $L^{\mu\nu}H_\mu H_\nu^*$ is conveniently expressed through $\bm{\mathcal H}=(H_x,H_y,H_z)$ and
\begin{align}
\mathcal U
&\equiv\widehat{\bm n}\cdot\bm{\mathcal H}
=\frac{\sin\theta_\ell}{\sqrt{2}}
\left(\mathcal H_-e^{i\phi}-\mathcal H_+e^{-i\phi}\right)
+\cos\theta_\ell\,\mathcal H_0,
\label{eq:U-definition}\\
\mathcal J
&\equiv
i\widehat{\bm n}\cdot
\left(\bm{\mathcal H}\times\bm{\mathcal H}^{*}\right),\label{eq:J-definition}
\end{align}
where $\widehat{\bm n}$ is defined in Eq.~\eqref{eq:q-rest-leptons} and $\mathcal J$ is real.

\subsection{Coherent \texorpdfstring{$S$- and $P$-wave}{S- and P-wave}
amplitudes} \label{subsec:SP-cascade}
In the dilepton rest frame, $P^\mu=(E_P,0,0,|\boldsymbol P|)$. We choose the $P$-wave polarizations as
\begin{equation}
\varepsilon^\mu(0)=\frac{1}{\sqrt{s}}(|\boldsymbol P|,0,0,E_P),
\qquad
\varepsilon^\mu(\pm)=\frac{1}{\sqrt{2}}(0,\mp1,-i,0).
\end{equation}
The production and strong decay vertices use $\varepsilon^*$ and $\varepsilon$, respectively.

The kaon angle enters through the Wigner functions
$d^1_{00}=\cos\theta_K$ and $d^1_{\pm0}=\mp\sin\theta_K/\sqrt{2}$.
The covariant-current helicity components are
\begin{align}
\mathcal H_t&=-(S_t+P_t\cos\theta_K),
&
\mathcal H_0&=S_0+P_0\cos\theta_K,
\nonumber\\
\mathcal H_+&=-\frac{\sin\theta_K}{\sqrt{2}}P_+,
&
\mathcal H_-&=\frac{\sin\theta_K}{\sqrt{2}}P_-.
\label{eq:SP-cascade-helicities}
\end{align}
With the common wave phases fixed as in the cascade definitions, lowering the spatial current index gives the relative sign between the timelike and longitudinal components. Both $P_t$ and $P_0$ multiply $d^1_{00}$, corresponding to the helicity-zero component of the spin-one $K\pi$ state.

With $\Delta=q^2-m_\ell^2$ and $r_\ell=m_\ell^2/q^2$, the contraction with the leptonic tensor is
\begin{equation}
\mathcal W
\equiv L^{\mu\nu}H_\mu H_\nu^*
=4\Delta\left[r_\ell|\mathcal H_t|^2-2r_\ell\operatorname{Re}(\mathcal H_t\mathcal U^*)
+|\bm{\mathcal H}|^2-(1-r_\ell)|\mathcal U|^2+\mathcal J \right],
\label{eq:W-master}
\end{equation}
where $\mathcal U$ and $\mathcal J$ are defined in Eqs.~\eqref{eq:U-definition} and \eqref{eq:J-definition}. Substituting Eq.~\eqref{eq:SP-cascade-helicities}  gives the $S$--$P$ interference and azimuthal harmonics up to second order. The $\sin 2\phi$ coefficient vanishes for transverse $P$-wave amplitudes with a common phase. The timelike terms are proportional to $r_\ell$.

For a pure $S$ wave, Eq.~\eqref{eq:W-master} reduces to
\begin{equation}
\mathcal W_S=4\Delta\left[(1-c_\ell^2)|S_0|^2+
                r_\ell|S_t+c_\ell S_0|^2\right].
\end{equation}
It is independent of $c_K$ and $\phi$.

\subsection{\texorpdfstring{Phase-space normalization}{Phase-space normalization}} \label{subsec:fivefold-normalization}

The four-body phase space factorizes as
\begin{align}
\dd\Phi_4 =
\frac{\dd s}{2\pi}\frac{\dd q^2}{2\pi}
\dd\Phi_2(p;P,q)
\dd\Phi_2(P;p_K,p_\pi)
\dd\Phi_2(q;p_\ell,p_\nu),\label{eq:phase-space-recursion}
\end{align}
with
\begin{align}
\dd\Phi_2(R;p_1,p_2)
=\frac{|\bm p_1|}{16\pi^2\sqrt{R^2}}\,
\dd\Omega,
\end{align}
where $|\bm p_1|$ is evaluated in the rest frame of $R$. We integrate the overall orientation of the $K\pi$ momentum
and the common azimuth, giving factors of $4\pi$ and $2\pi$,
respectively. Combined with the three two-body phase spaces and
the two invariant-mass factors, this gives
$8\pi^2/[(2\pi)^2(16\pi^2)^3]=1/(2^{11}\pi^6)$. The remaining
phase space is
\begin{equation}
\frac{\dd^5\Phi_4}
{\dd q^2\,\dd s\,\dd c_\ell\,\dd c_K\,\dd\phi}
=\frac{p_D^{(2)}p_K^{(2)}p_\ell^{(2)}}
{2^{11}\pi^6m_D\sqrt{s}\,Q}. \label{eq:fivefold-phase-space}
\end{equation}
The flux factor $1/(2m_D)$ and the squared weak prefactor
$G_F^2|V_{cs}|^2/2$ from Eq.~\eqref{eq:weak-amplitude} then give the
spin-summed Born-level rate,
\begin{equation}
\frac{\dd^5\Gamma}
{\dd q^2\,\dd s\,\dd c_\ell\,\dd c_K\,\dd\phi}
=\frac{G_F^2|V_{cs}|^2
p_D^{(2)}p_K^{(2)}p_\ell^{(2)}}
{2^{13}\pi^6m_D^2\sqrt{s}\,Q}\,
\mathcal W,
\label{eq:complete-fivefold-rate}
\end{equation}
with $\mathcal W$ given in Eq.~\eqref{eq:W-master}. The strong decay couplings are included in the reduced partial-wave amplitudes, while the $K\pi$ two-body phase space is included in Eq.~\eqref{eq:fivefold-phase-space}.

\subsection{Projected observables and angular interference}
\label{subsec:fivefold-observables}

The one-dimensional spectra follow by integrating Eq.~\eqref{eq:complete-fivefold-rate} over the remaining kinematic variables. In particular,
\begin{equation}
\frac{\dd\Gamma}{\dd q^2}=
\int_{(m_K+m_\pi)^2}^{(m_D-\sqrt{q^2})^2}\dd s
\int_{-1}^{1}\dd c_\ell
\int_{-1}^{1}\dd c_K
\int_0^{2\pi}\dd\phi\,
\frac{\dd^5\Gamma}
{\dd q^2\,\dd s\,\dd c_\ell\,\dd c_K\,\dd\phi}.
\label{eq:q2-projection}
\end{equation}
The lepton forward--backward asymmetry is defined as
\begin{equation}
A_{\rm FB}(q^2)
=\frac{\displaystyle\int_0^1\dd c_\ell\,
\frac{\dd^2\Gamma}{\dd q^2\,\dd c_\ell}
-
\displaystyle\int_{-1}^0\dd c_\ell\,
\frac{\dd^2\Gamma}{\dd q^2\,\dd c_\ell}}
{\displaystyle\frac{\dd\Gamma}{\dd q^2}},
\label{eq:AFB-definition}
\end{equation}
where the double differential rate is obtained by integrating over $s$, $c_K$, and $\phi$.

The $S$- and $P$-wave amplitudes contribute coherently to the physical $K\pi$ final state. Their interference appears in the angular distribution but vanishes after integration over the full angular range. From Eq.~\eqref{eq:SP-cascade-helicities}, the longitudinal contribution contains
\begin{equation}
|\mathcal H_0|^2=|S_0|^2+c_K^2|P_0|^2+2c_K \operatorname{Re}(S_0P_0^*).
\end{equation}
The remaining interference terms are included in Eq.~\eqref{eq:W-master}. Upon integration over the lepton angles, the $S$--$P$ interference is odd in $c_K$ and therefore satisfies
\begin{equation}
\int_{-1}^{1}\dd c_\ell
\int_{-1}^{1}\dd c_K
\int_0^{2\pi}\dd\phi\,
\frac{\dd^5\Gamma_{SP}}
{\dd q^2\,\dd s\,\dd c_\ell\,\dd c_K\,\dd\phi}
=0,
\label{eq:SP-full-angle-cancellation}
\end{equation}
at fixed $(q^2,s)$, where $\Gamma_{SP}$ denotes the interference contribution.

The interference can be isolated through angular projections. In the $S+P$ approximation, the pure $S$- and $P$-wave contributions to the kaon-angle distribution are even in $c_K$, while their interference is odd. The forward--backward projection isolates this odd component \cite{MeissnerWang2014, FOCUS2002, BABAR2011, BESIII2016}. 

For a nonuniform angular efficiency, the accepted
interference contribution in a kinematic region
$\mathcal R$ is
\begin{equation}
\Gamma_{SP}^{\varepsilon}(\mathcal R)=
\int_{\mathcal R}\dd q^2\,\dd s
\int_{-1}^{1}\dd c_\ell
\int_{-1}^{1}\dd c_K
\int_0^{2\pi}\dd\phi\,
\varepsilon(q^2,s,c_\ell,c_K,\phi)
\frac{\dd^5\Gamma_{SP}}
{\dd q^2\,\dd s\,\dd c_\ell\,\dd c_K\,\dd\phi}.
\label{eq:SP-accepted-rate}
\end{equation}
An efficiency with a nonzero projection onto the interference terms
leaves a residual contribution to the accepted rate.

\section{Numerical Results and Physical Implications}
\label{sec:numerics}

\subsection{Form-factor inputs and on-shell results}
\label{subsec:numerical-inputs}

We use the isospin-limit covariant light-front (CLF) form factors of Ref.~\cite{Verma2012} for the $D\to K$, $D\to K^*(892)$, and $D\to K_0^*(1430)$ transitions. Their $q^2$ dependence is parametrized as
\begin{equation}
f(q^2)=\frac{f(0)}{\displaystyle1-au+bu^2}, 
\qquad
u=\frac{q^2}{m_D^2},
\label{eq:clf-shape}
\end{equation}
with the parameters in Table~\ref{tab:clf-inputs}. For $D\to K^*(892)$, we impose $A_0(0)=A_3(0)$ using Eq.~\eqref{eq:A3-def}, which gives $A_0(0)\simeq0.79$. The form-factor ratios are $r_V=1.36$ and $r_2=0.83$.

\begin{table}[htbp]
\centering
\caption{CLF form-factor parameters from Ref.~\cite{Verma2012}. The tabulated $A_0(0)$ is the published value before imposing $A_0(0)=A_3(0)$.}
\label{tab:clf-inputs}
\begin{tabular}{llccc}
\toprule
Transition & Form factor & $f(0)$ & $a$ & $b$\\
\midrule
$D\to K$ & $f_+$ & 0.79 & 1.05 & 0.25\\
& $f_0$ & 0.79 & 0.47 & 0.00\\
$D\to K^*(892)$ & $V$ & 0.98 & 1.10 & 0.32\\
& $A_0$ & 0.78 & 1.01 & 0.34\\
& $A_1$ & 0.72 & 0.45 & 0.01\\
& $A_2$ & 0.60 & 0.89 & 0.21\\
$D\to K_0^*(1430)$ & $F_1$ & 0.47 & 0.94 & 0.19\\
& $F_0$ & 0.47 & $-0.31$ & 0.08\\
\bottomrule
\end{tabular}
\end{table}

For the auxiliary $D\to\kappa$ form factors entering Eq.~\eqref{eq:kappa-cascade-matching}, we adopt the phenomenological normalizations \cite{WangFanHaoHsiao2026,HsiaoEtAl2024}
\begin{equation}
F_{\rm 2q}=0.82\pm0.05,\qquad
F_{\rm 4q}=0.36\pm0.02,
\label{eq:accepted-scalar-normalizations}
\end{equation}
corresponding to the two-quark and four-quark scenarios of those
references. They set the scalar production strength in the respective
models. We use the $F_1^{D\kappa}$ shape of Ref.~\cite{WangFanHaoHsiao2026}
and take
\begin{equation}
F_1^{D\kappa}(q^2)=\frac{F}{(1-q^2/m_D^2)^2}, \qquad
F_0^{D\kappa}(q^2)=\frac{F}{(1-q^2/m_D^2)^{n_0}},\qquad
F\equiv F_1^{D\kappa}(0), \label{eq:theory-scalar-shapes}
\end{equation}
where $n_0=0,1,2$ specifies the assumed shape of the timelike form factor
at fixed $F_0^{D\kappa}(0)=F$.

The single-meson and four-body calculations use the same weak and
lifetime inputs, $G_F=1.1663788\times10^{-5}\,\mathrm{GeV}^{-2}$,
$|V_{cs}|=0.97349$, and $\tau_{D^+}=1.5694033\times10^{12}\,\mathrm{GeV}^{-1}$. The CKM value is from the global fit in Ref.~\cite{PDG2026}, which also supplies the particle masses.

\begin{table}[htbp]
\centering
\caption{On-shell branching fractions and $K^*(892)$ helicity fractions, treating the final mesons as stable particles. The helicity rates include the corresponding lepton-mass weights.} \label{tab:clf-rates}
\begin{tabular}{lrr}
\toprule
Quantity & Electron & Muon\\
\midrule
$\mathcal B(D^+\to\bar K^0\ell^+\nu)$ [\%]
& {10.27} & {10.02}\\
$\mathcal B(D^+\to\bar K^{*0}\ell^+\nu)$ [\%]
& {7.29} & {6.90}\\
$\Gamma_+/\Gamma$ [\%] & 9.76 & 9.95\\
$\Gamma_-/\Gamma$ [\%] & 35.42 & 35.74\\
$\Gamma_0/\Gamma$ [\%] & 54.82 & 51.33\\
$\Gamma_t/\Gamma$ [\%] & $4.20\times10^{-4}$ & 2.98\\
$\mathcal B(D^+\to\bar K_0^*(1430)^0\ell^+\nu)$ [\%]
& {$2.92\times10^{-2}$} & $2.22\times10^{-2}$\\
\bottomrule
\end{tabular}
\end{table}

Integrating the one-meson rates in Sec.~\ref{sec:formfactors} with finite charged-lepton masses gives the results in Table~\ref{tab:clf-rates}. The longitudinal fraction among the spatial helicities, $F_L^{\rm spatial}=\Gamma_0/(\Gamma_++\Gamma_-+\Gamma_0)$, is $54.82\%$ for electrons and $52.91\%$ for muons. The integrated muon-to-electron rate ratios are
\begin{equation}
R_{K^*}^{\mu/e}=94.60\%, \qquad
R_K^{\mu/e}=97.55\%. \label{eq:clf-lfu}
\end{equation}
Applying the initial- and final-meson wave-function variations of Ref.~\cite{Verma2012} one at a time, coherently across $V,A_0,A_1,A_2$ and with $A_0(0)=A_3(0)$ imposed throughout, gives $K^*$ branching-fraction ranges of $[7.01,7.57]\%$ for electrons and $[6.64,7.16]\%$ for muons.

The CLF $D\to K$ input gives $f_+^{DK}(0)=0.79$, while the
Fermilab/MILC lattice calculation gives $0.7452(31)$
\cite{FermilabMILC2023}. The BESIII value
$f_+^{DK}(0)|V_{cs}|=0.7171$ corresponds to $f_+^{DK}(0)\simeq0.737$
with the CKM input used here \cite{BESIII2024DK}.
Rescaling the common $f_{+,0}^{DK}(0)$ to this value at fixed CLF
$q^2$ shapes reduces the electronic branching fraction from $10.27\%$
to $8.93\%$, compared with the BESIII result
$(8.864\pm0.039\pm0.082)\%$ \cite{BESIII2024DK}.

\subsection{Resonance inputs and four-body integration}
\label{subsec:finite-width-model}

For $D^+\to K^-\pi^+\ell^+\nu$, we use the $K^*(892)$ $P$-wave amplitude of Eqs.~\eqref{eq:P-reduced-amplitudes} and \eqref{eq:P-lineshape-factor}, together with the $\kappa$ contribution defined by Eqs.~\eqref{eq:kappa-cascade-matching} and \eqref{eq:S-reduced-identification}. The $P$-wave running width and vertex factor are given in Eqs.~\eqref{eq:theory-P-width} and \eqref{eq:P-vertex-factor}. We use $m_{K^*}=895.55\,\mathrm{MeV}$,
$\Gamma_{K^*}^{0}=47.30\,\mathrm{MeV}$, and
$r_{\rm BW}=3.00\,\mathrm{GeV}^{-1}$. For the scalar resonance, we take
\begin{equation}
\Gamma_S(s)=\Gamma_S^0
\frac{p(s)}{p(m_S^2)}\frac{m_S}{\sqrt{s}},
\label{eq:theory-S-width}
\end{equation}
with the real-axis Breit--Wigner parameters
$(m_S,\Gamma_S^0)=(845,468)\,\mathrm{MeV}$ \cite{ChengChiangZhang2022}.
To vary the scalar line shape and its phase, we also use
$D_S(s)-\Gamma_S^2(s)/4$ with the same real-axis parameters
\cite{WangFanHaoHsiao2026}.

Assuming saturation of the strong widths by $K\pi$, the charged-channel couplings satisfy
\begin{equation}
\frac{g_{K^*K\pi}^2p^3(m_{K^*}^2)}
     {6\pi m_{K^*}^2}
=\frac{2}{3}\Gamma_{K^*}^{0},
\qquad
\frac{g_S^2p(m_S^2)}{8\pi m_S^2}
=\frac{2}{3}\Gamma_S^0,
\label{eq:theory-strong-normalization}
\end{equation}
giving $g_{K^*K\pi}\simeq4.40$ and $g_S\simeq4.70\,\mathrm{GeV}$.
The factor $2/3$ is included in the squared couplings, which enter
the four-body rate directly. In the narrow-width limit the $P$-wave
integral over $s$ gives $g_{K^*K\pi}^2p^3(m_{K^*}^2)/
(6\pi m_{K^*}^2\Gamma_{K^*}^0)=2/3$, as in Eq.~\eqref{eq:NWA-rate}.

The $s$ dependence of the weak $P$-wave form factors in Eq.~\eqref{eq:P-running-mass} is given as
\begin{align}
A_1(q^2,s)&=
\frac{m_D+m_{K^*}}{m_D+\sqrt{s}}A_1(q^2),
\qquad
\{A_2,V\}(q^2,s)=
{\frac{m_D+\sqrt{s}}{m_D+m_{K^*}}\{A_2,V\}(q^2)},
\nonumber\\
A_0(q^2,s)&=
\frac{(m_D+m_{K^*})A_1(0)-(m_D^2-s)A_2(0)/(m_D+m_{K^*})}{2\sqrt{s}}\,
\frac{1}{1-1.01u+0.34u^2}.
\label{eq:offshell-basis-mapping}
\end{align}
The functions on the right-hand side are the on-shell CLF inputs in Eq.~\eqref{eq:clf-shape}. The normalization of $A_0$ imposes $A_0(0,s)=A_3(0,s)$ at each $s$.

For the integration, we use $\bar P_\lambda=\sqrt{q^2}P_\lambda$
and $\bar S_j=\sqrt{q^2}S_j$.
{
The common kinematic weight for the angular projections is
\begin{equation}
w(q^2,s)=
\frac{G_F^2|V_{cs}|^2\sqrt{\lambda_D(q^2,s)}}{192\pi^3m_D^3}
\left(1-\frac{m_\ell^2}{q^2}\right)^2
\frac{p(s)}{8\pi^2\sqrt{s}},
\label{eq:rate-weight}
\end{equation}
where $p(s)$ is the $K\pi$ breakup momentum in
Eq.~\eqref{eq:P-breakup-momentum}.
\par}
The angle-integrated rate is
\begin{align}
\frac{\dd^2\Gamma}{\dd q^2\dd s}
&=w(q^2,s)\left\{
\left(
1+\frac{m_\ell^2}{2q^2}
\right)|\bar S_0|^2+\frac{3m_\ell^2}{2q^2}|\bar S_t|^2
+\frac{1}{3}\left[
\left(
1+\frac{m_\ell^2}{2q^2}
\right)\sum_{\lambda=\pm,0}|\bar P_\lambda|^2
+\frac{3m_\ell^2}{2q^2}|\bar P_t|^2
\right]\right\},\label{eq:theory-angle-integrated}
\end{align}
The factor $1/3$ follows from the spin-one decay-angle integration in the reduced-amplitude convention.

The four-body calculation uses $m_e=0$ and retains $m_\mu$. Full-range
results integrate the retained $S$ and $P$ waves over the region in
Eq.~\eqref{eq:two-hadron-kinematics}, with complete angular coverage.

\subsection{Branching fractions and mass distributions}
\label{subsec:scalar-scenarios}
With $F= F_1^{D\kappa}(0)=F_0^{D\kappa}(0)$, the scalar amplitudes are proportional to $F$. We define $b_P=100\mathcal B_P$ and $c_S=100\mathcal B_S/F^2$. For complete angular acceptance, the scalar and total branching fractions and the scalar fraction are
\begin{equation}
\mathcal B_S=\frac{c_SF^2}{100},
\qquad
\mathcal B_{\rm total}=\frac{b_P+c_SF^2}{100},
\qquad
f_S=\frac{c_SF^2}{b_P+c_SF^2}.
\label{eq:scalar-rate-fraction}
\end{equation}
Integrating Eq.~\eqref{eq:theory-angle-integrated} gives the coefficients in Table~\ref{tab:theory-finite}. The finite-width $P$-wave electron branching fraction is {$4.40\%$}, while Eq.~\eqref{eq:NWA-rate} gives {$4.86\%$} in the narrow-width approximation. The corresponding muon-to-electron ratio is $R_P^{\mu/e}=94.48\%$. For the scalar contribution, $R_S^{\mu/e}$ is $94.86\%$, $96.06\%$, and $97.77\%$ for $n_0=0,1,2$, respectively. Substituting the normalizations in Eq.~\eqref{eq:accepted-scalar-normalizations} into Eq.~\eqref{eq:scalar-rate-fraction} gives the results in Table~\ref{tab:scalar-scenarios}. The common form-factor shapes and resonance parameters yield a scalar-rate ratio $(F_{\rm 2q}/F_{\rm 4q})^2=5.19$. For $n_0=2$, the total muon-to-electron ratios are
\begin{equation}
R_{\rm total,2q}^{\mu/e}=95.34\%, \qquad
R_{\rm total,4q}^{\mu/e}=94.69\%. \label{eq:scenario-total-lfu}
\end{equation}
Varying $n_0$ from $0$ to $2$ changes $\mathcal B_{S,2q}^{\mu}$ from $1.48\%$ to {$1.52\%$} and $\mathcal B_{S,4q}^{\mu}$ from $2.85\times10^{-1}\%$ to {$2.93\times10^{-1}\%$}.

\begin{table}[htbp]
\centering
\caption{Integrated rate coefficients for $D^+\to K^-\pi^+\ell^+\nu$. {The full mass range and the Breit--Wigner denominator specified after Eq.~\eqref{eq:kappa-cascade-matching} are used unless indicated.} The coefficients are defined by $b_P=100\mathcal B_P$ and $c_S=100\mathcal B_S/F^2$.} \label{tab:theory-finite}
\begin{tabular}{lrr}
\toprule
Channel/model & $b_P$ & $c_S$\\
\midrule
$e$ & {4.40} & 2.32\\
$\mu$, $n_0=0$ & {4.16} & 2.20\\
$\mu$, $n_0=1$ & {4.16} & {2.22}\\
$\mu$, $n_0=2$ & {4.16} & {2.26}\\
$e$, shifted scalar denominator & {4.40} & {2.32}\\
$e$, $0.80<m_{K\pi}<1.00\ {\rm GeV}$ & {4.08} & 0.89\\
\bottomrule
\end{tabular}
\end{table}

\begin{table}[htbp]
\centering
\caption{Branching fractions and scalar fractions for the two normalization scenarios, using the full mass range, Eq.~\eqref{eq:theory-S-width}, and $n_0=2$. The errors on $\mathcal B_S$ are obtained from $c_S(F\pm\sigma_F)^2/100$ with all other inputs fixed. Total branching fractions and scalar fractions are central values.} \label{tab:scalar-scenarios}
\begin{tabular}{llrrr}
\toprule
Normalization & Lepton & $\mathcal B_S$ [\%]
& $\mathcal B_{\rm total}$ [\%] & $f_S$ [\%]\\
\midrule
Two-quark, $F=0.82$ & $e$
& $1.56^{+0.20}_{-0.18}$ & {5.96} & 26.13\\
& $\mu$ & {$1.52^{+0.19}_{-0.18}$} & {5.68} & 26.79\\
Four-quark, $F=0.36$ & $e$
& $0.30^{+0.03}_{-0.03}$ & {4.70} & 6.38\\
& $\mu$ & $0.29^{+0.03}_{-0.03}$ & {4.45} & 6.59\\
\bottomrule
\end{tabular}
\end{table}

At fixed $m\equiv m_{K\pi}=\sqrt{s}$, integration over $q^2$ gives the
branching-fraction density for each partial wave $L=S,P$,
\begin{equation}
\frac{\dd\mathcal B_L}{\dd m}=2m\tau_{D^+}
\int_{m_\ell^2}^{({m_D}-m)^2}\!\dd q^2\,
\left.
\frac{\dd^2\Gamma_L}{\dd q^2\dd s}
\right |_{s=m^2}.
\label{eq:mass-density}
\end{equation}
The relative scalar contribution at each mass is then
described by
\begin{equation}
f_S(m)=\frac{\dd\mathcal B_S/\dd m}
{\dd\mathcal B_S/\dd m+\dd\mathcal B_P/\dd m}. \label{eq:local-scalar-fraction}
\end{equation}
For a finite mass window $W$, integrating the spectrum in Eq.~\eqref{eq:mass-density} gives the partial branching fraction,
\begin{equation}
\mathcal B_L(W)=
\int_W\dd m\,\frac{\dd\mathcal B_L}{\dd m}.\label{eq:mass-window-rate}
\end{equation}
The scalar fraction within this window follows from the integrated contributions,
\begin{equation}
f_S(W)=\frac{\mathcal B_S(W)}
{\mathcal B_S(W)+\mathcal B_P(W)}.\label{eq:window-scalar-fraction}
\end{equation}

\begin{figure}[htbp]
\centering
\includegraphics[width=\textwidth]{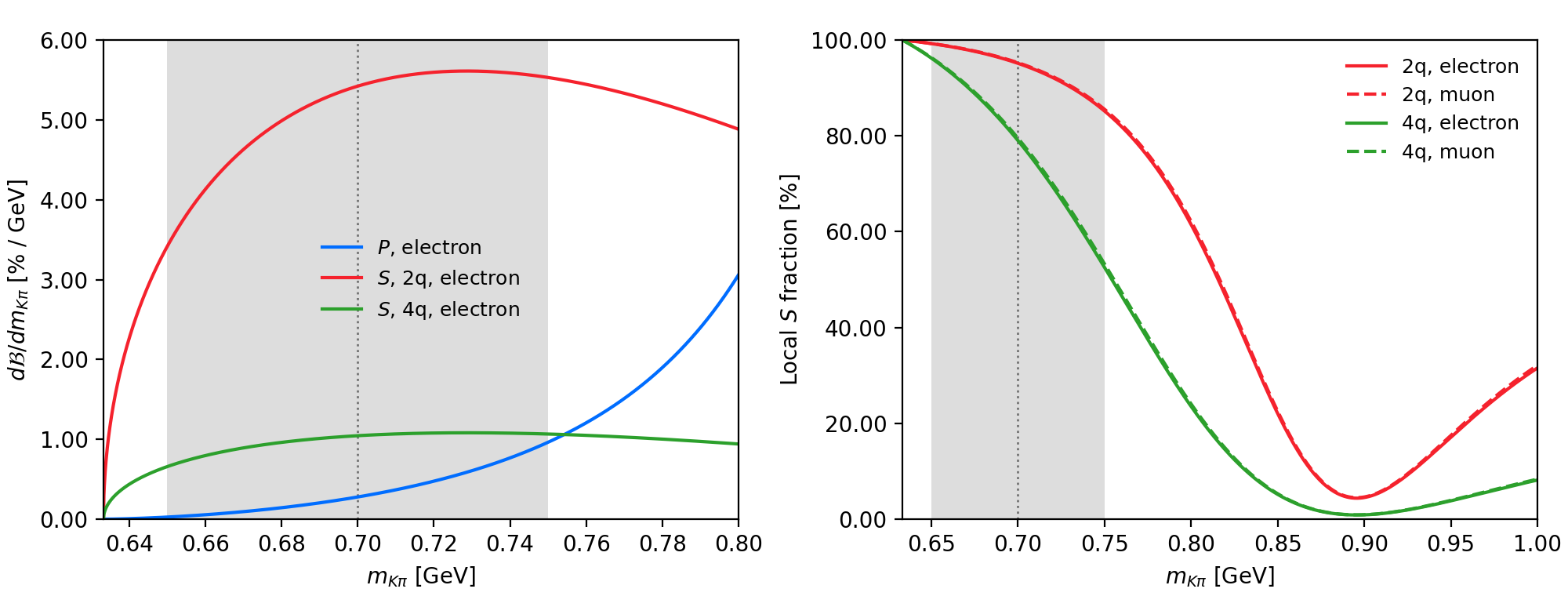}
\caption{Electron partial branching-fraction densities near the $K\pi$ threshold (left) and local scalar fractions for electrons (solid) and muons (dashed, $n_0=2$) (right). Shading indicates $0.65<m_{K\pi}<0.75\ {\rm GeV}$, and the dotted line marks $m_{K\pi}=0.70\ {\rm GeV}$.} \label{fig:low-mass-S}
\end{figure}

We evaluate the mass spectra and local scalar fractions at $m=0.70\ {\rm GeV}$, with the results listed in Table~\ref{tab:local-700}. Integrating over $W=[0.65,0.75]\ {\rm GeV}$ gives the partial branching fractions and window-integrated scalar fractions in Table~\ref{tab:low-mass-window}. The low-mass window contains $32.94\%$ of the electron scalar rate and $0.79\%$ of the electron $P$-wave rate. Near threshold, the phase-space factor and the vertex $F_P(s)=2p(s)$ give mass densities proportional to $p(s)$ and $p^3(s)$ for the $S$ and $P$ waves, respectively. Together with the $K^*(892)$ propagator below its peak, this momentum dependence suppresses the vector contribution at low $K\pi$ masses. In $0.80<m_{K\pi}<1.00\ {\rm GeV}$, the electron scalar fractions are $12.77\%$ and $2.74\%$ for the two-quark and four-quark scenarios, respectively. Figure~\ref{fig:low-mass-S} shows the mass dependence.

\begin{table}[htbp]
\centering
\caption{{Mass densities and scalar fractions at $m_{K\pi}=0.70\ {\rm GeV}$, using Eq.~\eqref{eq:theory-S-width} and $n_0=2$. Mass densities are in $\%/{\rm GeV}$ and scalar fractions are in percent.}} \label{tab:local-700}
\begin{tabular}{lrrrrr}
\toprule
Lepton & $\dd\mathcal B_P/\dd m$
& $\dd\mathcal B_{S,2q}/\dd m$
& $\dd\mathcal B_{S,4q}/\dd m$
& $f_{S,2q}(m)$ & $f_{S,4q}(m)$\\
\midrule
$e$ & 0.28 & {5.42} & 1.05 & 95.13 & 79.01\\
$\mu$ & 0.27 & {5.37} & 1.04 & 95.27 & 79.50\\
\bottomrule
\end{tabular}
\end{table}

\begin{table}[htbp]
\centering
\caption{{Partial branching fractions and scalar fractions in $W=[0.65,0.75]\ {\rm GeV}$, with the same inputs as Table~\ref{tab:local-700}. All entries are in percent.}} \label{tab:low-mass-window}
\begin{tabular}{lrrrrr}
\toprule
Lepton & $\mathcal B_P(W)$ & $\mathcal B_{S,2q}(W)$
& $\mathcal B_{S,4q}(W)$ & $f_{S,2q}(W)$ & $f_{S,4q}(W)$\\
\midrule
$e$ & $3.47\times10^{-2}$ & 0.51
& {$9.89\times10^{-2}$} & 93.67 & 74.03\\
$\mu$ & {$3.33\times10^{-2}$} & 0.51
& {$9.80\times10^{-2}$} & 93.85 & 74.62\\
\bottomrule
\end{tabular}
\end{table}

{
The full-range electron branching fractions of the two benchmarks are
{$5.96\%$} and {$4.70\%$}, compared with $3.77\%$ from BESIII and
$4.00\%$ from BaBar \cite{BESIII2016,BABAR2011}.
Combining the BESIII central values of the total rate and the $S$-wave
fraction gives $\mathcal B_S^e\simeq0.228\%$ and a non-$S$-wave
rate of $3.54\%$. BaBar reports $\mathcal B(D^+\to\bar K^{*0}e^+\nu_e)
\mathcal B(\bar K^{*0}\to K^-\pi^+)=3.77\%$. The common CLF
$P$-wave rate of {$4.40\%$} exceeds both values. Its normalization
is sensitive to the CLF form factors, including $A_1(0)=0.72$.
BaBar's $A_1(0)=0.6200$ is defined in the narrow-width approximation
\cite{BABAR2011}.

We introduce a BESIII-normalized benchmark by scaling all $P$-wave
helicities by $\xi_P$ and fixing $F$ using the scalar rate. In the
$S+P$ truncation, the two scales satisfy
\begin{equation}
\xi_P^2 b_P = 100(1-f_S^{e,\mathrm{exp}})\mathcal B^{e,\mathrm{exp}},
\qquad
c_S F_{\rm eff}^2 = 100 f_S^{e,\mathrm{exp}}\mathcal B^{e,\mathrm{exp}}.
\label{eq:besiii-rate-normalization}
\end{equation}
With the default line shapes these give {$\xi_P=0.897$} and
$F_{\rm eff}=0.314$. The normalized model gives a partial branching fraction of $3.37\%$ in
$0.80<m_{K\pi}<1.00~\mathrm{GeV}$, compared with the BESIII value
$(3.39\pm0.03\pm0.08)\%$ \cite{BESIII2016}.
\par}
{
As a scalar line-shape alternative we use the LASS-based production
parametrization of Ref.~\cite{BESIII2016}. The common $s$ dependence
of the two scalar helicities is replaced by
$\eta_S L_S(m)e^{i(\delta_{\rm BG}+\delta_R)}$, with
\begin{align}
\cot\delta_{\rm BG}&=\frac{1}{a p(s)}+\frac{b\,p(s)}2,\qquad
\delta_R=-\arg D_R(s),\nonumber\\
L_S(m)&=
\begin{cases}
P_L(m),&m\le m_R,\\
P_L(m_R)m_R\Gamma_R^0/|D_R(s)|,&m>m_R,
\end{cases}
\qquad
P_L(m)=1+r_L\sqrt{\frac{m^2}{(m_K+m_\pi)^2}-1}.
\label{eq:lass-production}
\end{align}
Here $D_R(s)=m_R^2-s-i m_R\Gamma_R(s)$, where the width has the
form of Eq.~\eqref{eq:theory-S-width} with the heavy-scalar parameters.
The parameters $a=1.94\,\mathrm{GeV}^{-1}$,
$b=-0.81\,\mathrm{GeV}^{-1}$, and $r_L=0.08$ are the central
values of $a_{S,\rm BG}^{1/2}$, $b_{S,\rm BG}^{1/2}$, and
$r_S^{(1)}$ in the $S+P$ fit of Ref.~\cite{BESIII2016},
respectively. For the $K_0^*(1430)$ term in the LASS parametrization,
we use $m_R=1.425\,\mathrm{GeV}$
and $\Gamma_R^0=0.270\,\mathrm{GeV}$. The scalar helicities retain
the same weak $q^2$ shapes as the baseline. Defining
$\widehat F_i=F_i^{D\kappa}/F$ and
$C_S^{\rm LASS}(s)=\eta_S L_S(m)e^{i(\delta_{\rm BG}+\delta_R)}$, we use
\begin{align}
S_0^{\rm LASS}(q^2,s)&=C_S^{\rm LASS}(s)
    \frac{\sqrt{\lambda_D(q^2,s)}}{\sqrt{q^2}}\,\widehat F_1(q^2),
    \nonumber\\
S_t^{\rm LASS}(q^2,s)&=C_S^{\rm LASS}(s)
    \frac{m_D^2-s}{\sqrt{q^2}}\,\widehat F_0(q^2).
\label{eq:lass-helicities}
\end{align}
The shape $L_S$ is dimensionless. The BESIII electron $S$-wave rate
fixes the scale to $\eta_S=3.1978\,\mathrm{GeV}^{-1}$ for the
positive production-sign convention used here. This scale includes
the scalar normalization of both helicities.
\par}

\subsection{Angular distributions and interference}
\label{subsec:numerical-interference}
Integrating over the lepton angles gives the kaon-angle distribution,
\begin{align}
\frac{\dd^3\Gamma}{\dd q^2\dd s\dd c_K}
=\frac{w}{2}\bigg\{&
\left(1+\frac{m_\ell^2}{2q^2}\right)
\left[
|\bar S_0+\bar P_0c_K|^2
+\frac{1-c_K^2}{2}
\left(|\bar P_+|^2+|\bar P_-|^2\right)
\right]+\frac{3m_\ell^2}{2q^2}|\bar S_t+\bar P_tc_K|^2
\bigg\},
\label{eq:theory-kaon-projection}
\end{align}
Here $w$ is given by Eq.~\eqref{eq:rate-weight}. The interference terms are odd in $c_K$ and determine the difference between the forward and backward rates.

To express their dependence on the scalar normalization and production phase, we write $\bar S_\alpha=Fe^{i\delta}\bar S_\alpha^{(1)}$ for $\alpha=0,t$, where $\bar S_\alpha^{(1)}$ is evaluated at $F=1$ and $\delta=0$. The integrated interference coefficient is
\begin{equation}
j=100\tau_{D^+}
\int\!\dd q^2\dd s\,w
\left[\left(1+\frac{m_\ell^2}{2q^2}\right)\bar S_0^{(1)}\bar P_0^*
+\frac{3m_\ell^2}{2q^2}\bar S_t^{(1)}\bar P_t^*
\right].\label{eq:theory-interference-coefficient}
\end{equation}
The integral uses the same kinematic region as $b_P$ and $c_S$.

The kaon forward--backward asymmetry measures the integrated odd contribution relative to the total rate,
\begin{equation}
A_{\rm FB}^K
\equiv
\frac{
\displaystyle\int_0^1\dd c_K\,\frac{\dd\Gamma}{\dd c_K}
-\displaystyle\int_{-1}^0\dd c_K\,\frac{\dd\Gamma}{\dd c_K}}
{\displaystyle\int_0^1\dd c_K\,\frac{\dd\Gamma}{\dd c_K}
+\displaystyle\int_{-1}^0\dd c_K\,\frac{\dd\Gamma}{\dd c_K}}. \label{eq:kaon-asymmetry-definition}
\end{equation}
Using Eqs.~\eqref{eq:scalar-rate-fraction}, \eqref{eq:theory-kaon-projection}, and \eqref{eq:theory-interference-coefficient}, we obtain
\begin{equation}
A_{\rm FB}^K(F,\delta)
=\frac{F\operatorname{Re}(e^{i\delta}j)}
{b_P+c_SF^2}. \label{eq:theory-kaon-asymmetry}
\end{equation}
The first angular moment probes the same odd contribution,
\begin{equation}
\langle c_K\rangle
\equiv
\frac{1}{\Gamma}
\int_{-1}^{1}\dd c_K\,c_K\frac{\dd\Gamma}{\dd c_K}
=\frac{2}{3}A_{\rm FB}^K.
\label{eq:kaon-first-moment}
\end{equation}
Varying the constant relative production phase $\delta$ gives the maximum asymmetry magnitude,
\begin{equation}
\max_\delta|A_{\rm FB}^K|
=\frac{F|j|}{b_P+c_SF^2}.
\label{eq:kaon-asymmetry-maximum}
\end{equation}

The envelope in Eq.~\eqref{eq:kaon-asymmetry-maximum} holds
for the specified line shapes and integration window when one
common constant production phase is varied. For an experimental
mass bin, one integrates the interference numerator with the
mass-dependent total relative phase over that bin and divides
by its integrated rate. In the elastic region, when the production
amplitudes have no additional discontinuities, the relative phase
follows the difference of the $I=1/2$ scattering phases modulo $\pi$
\cite{MeissnerWang2014,PelaezRodas2022}.

Table~\ref{tab:interference-coefficients} lists the coefficients obtained from Eq.~\eqref{eq:theory-interference-coefficient} for the mass ranges and scalar parameterizations considered above. Substituting the two scalar normalizations into Eq.~\eqref{eq:kaon-asymmetry-maximum} gives the full-range electron maxima
\begin{equation}
\max_\delta|A_{\rm FB,2q}^{K,e}|=28.47\%,
\qquad
\max_\delta|A_{\rm FB,4q}^{K,e}|=15.84\%.
\label{eq:scenario-asymmetry-envelopes}
\end{equation}
In $0.80<m_{K\pi}<1.00\ {\rm GeV}$, the corresponding maxima are $27.85\%$ and $13.63\%$. In $0.65<m_{K\pi}<0.75\ {\rm GeV}$, they are $29.50\%$ and $53.11\%$, respectively.

\begin{table}[htbp]
\centering
\caption{Integrated interference coefficients. The mass ranges and scalar denominators follow Table~\ref{tab:theory-finite}.} \label{tab:interference-coefficients}
\begin{tabular}{lrr}
\toprule
Channel/model & $\mathrm{Re}\,j$ & $\mathrm{Im}\,j$\\
\midrule
$e$ & 1.93 & 0.75\\
$\mu$, $n_0=0$ & {1.80} & 0.72\\
$\mu$, $n_0=1$ & 1.81 & 0.73\\
$\mu$, $n_0=2$ & 1.82 & 0.73\\
$e$, shifted scalar denominator & 1.75 & 1.01\\
$e$, $0.80<m_{K\pi}<1.00\ {\rm GeV}$ & 1.50 & 0.54\\
{$e$, $0.65<m_{K\pi}<0.75\ {\rm GeV}$} & 0.13 & 0.15\\
\bottomrule
\end{tabular}
\end{table}

\begin{figure}[htbp]
\centering
\includegraphics[width=\textwidth]{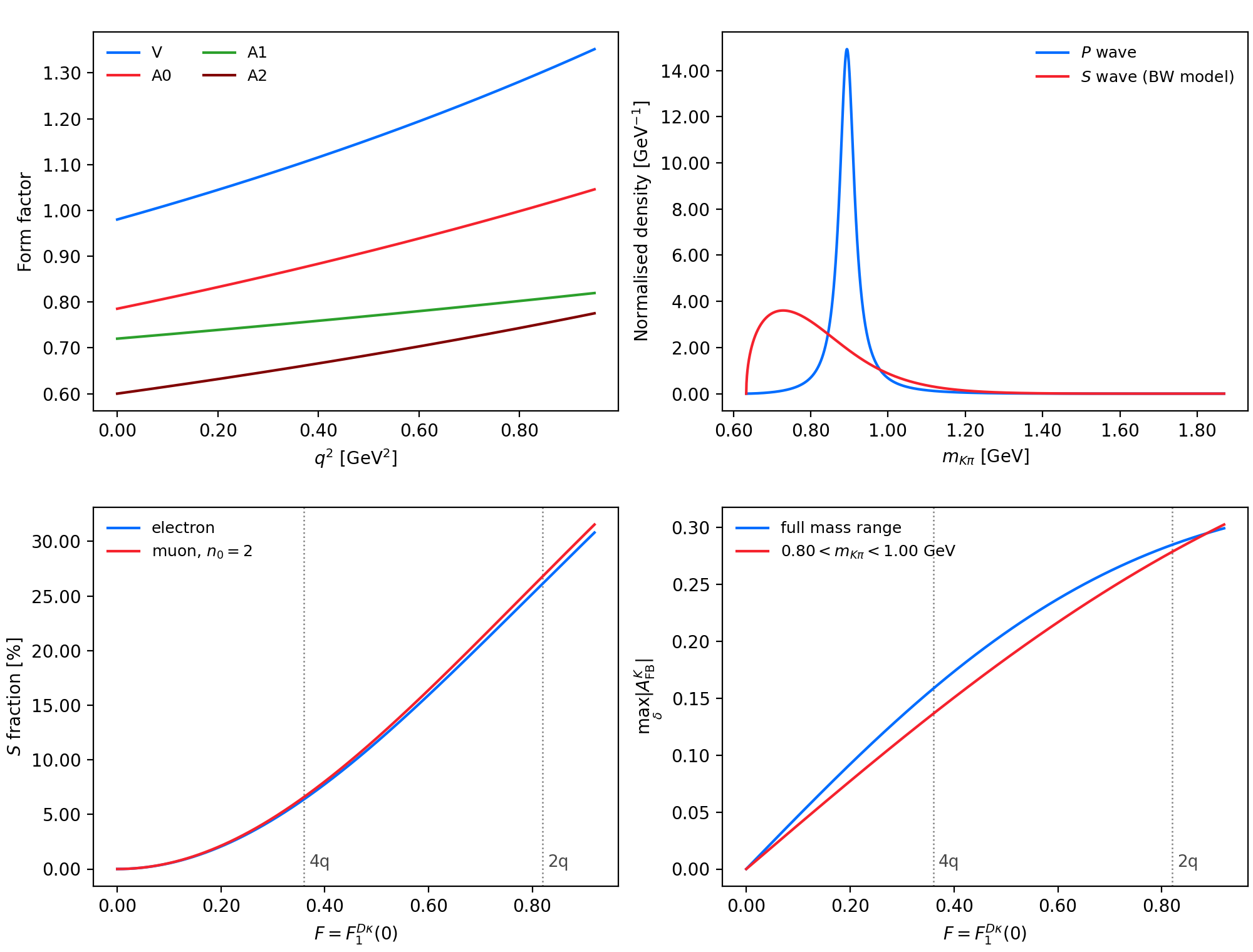}
\caption{{CLF form factors with $A_0(0)=A_3(0)$ (upper left), normalized $K\pi$ mass spectra (upper right), and the scalar fraction and maximum kaon forward--backward asymmetry as functions of $F$ (lower panels). The maxima are taken over a constant relative production phase. The dotted lines indicate $F_{\rm 4q}=0.36$ and $F_{\rm 2q}=0.82$. The muon scalar contribution uses $n_0=2$.}}
\label{fig:numerical-benchmarks}
\end{figure}

The normalization dependence follows from Eq.~\eqref{eq:kaon-asymmetry-maximum}. The interference numerator grows linearly with $F$, while the scalar contribution to the denominator grows as $F^2$. For fixed $b_P$, $c_S$, and $j$, the maximum asymmetry magnitude reaches its largest value at $F=\sqrt{b_P/c_S}$, where the integrated scalar and vector rates are equal. This dependence accounts for the larger four-quark asymmetry maximum in the scalar-dominated low-mass window. Figure~\ref{fig:numerical-benchmarks} shows the scalar fraction and asymmetry maximum as functions of $F$, together with the CLF form factors and normalized mass spectra.

\begin{figure}[htbp]
\centering
\includegraphics[width=0.80\textwidth]{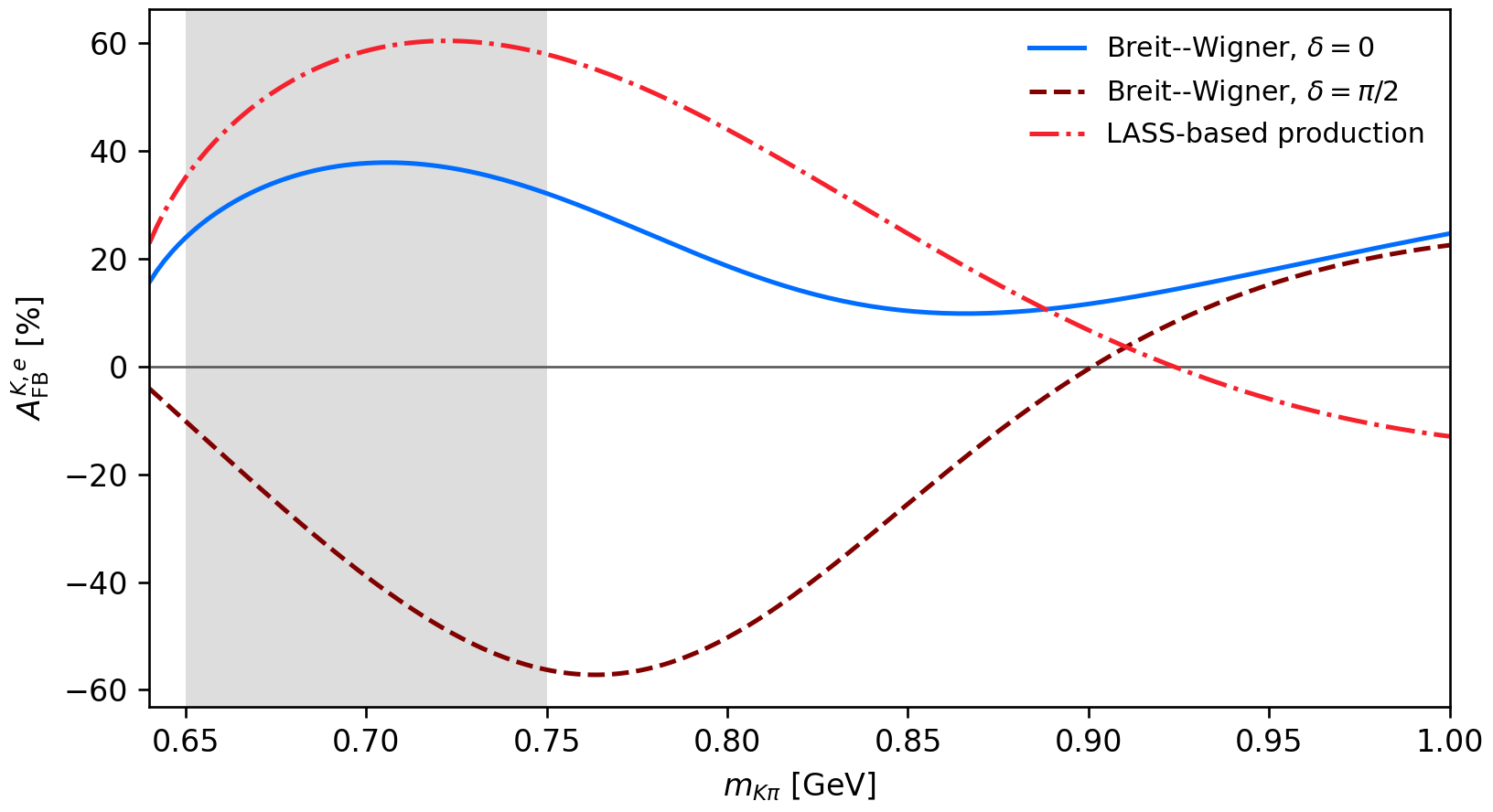}
\caption{{Mass-resolved kaon asymmetry in the electron mode with BESIII-normalized partial-wave rates. The two Breit--Wigner curves use $\delta=0$ and $\pi/2$. The LASS-based curve uses the mass-dependent scalar phase. The shaded band denotes the low-mass window.}}
\label{fig:kaon-mass-phase}
\end{figure}

For the mass-resolved electron asymmetry, we integrate
Eq.~\eqref{eq:theory-kaon-projection} over the allowed $q^2$ range
at fixed $s=m^2$ and take the forward--backward ratio in
Eq.~\eqref{eq:kaon-asymmetry-definition}. In
Fig.~\ref{fig:kaon-mass-phase}, both scalar prescriptions use the
same integrated electron partial-wave rates. The baseline curves
illustrate two constant relative production phases, while the
LASS-based curve uses the phase in Eq.~\eqref{eq:lass-production}
relative to the phase of the $K^*(892)$ propagator. The real
production scale is taken positive in the displayed convention.

\subsection{Lepton forward--backward asymmetry} \label{subsec:lepton-asymmetry} 
Integration over $c_K$ and $\phi$ removes the mixed $S$--$P$ terms.
The $P$-wave angular functions give a relative weight of $1/3$, so we define
\begin{align}
T_\pm &= |\bar P_\pm|^2/3, \qquad
L=|\bar S_0|^2+|\bar P_0|^2/3,\qquad
T_t=|\bar S_t|^2+|\bar P_t|^2/3, \nonumber\\
I_{0t}&=\operatorname{Re}\!\left(\bar S_t\bar S_0^*+\bar P_t\bar P_0^*/3\right),
\end{align}
The resulting lepton-angle projection of Eq.~\eqref{eq:complete-fivefold-rate} is
\begin{align}
\frac{\dd^3\Gamma}{\dd q^2\,\dd s\,\dd c_\ell}
=\frac{3w(q^2,s)}{8}\bigg\{&
 \big[(1-c_\ell)^2+r_\ell(1-c_\ell^2)\big]T_+
+\big[(1+c_\ell)^2+r_\ell(1-c_\ell^2)\big]T_-
\nonumber\\
&+2(1-c_\ell^2+r_\ell c_\ell^2)L
 +2r_\ell T_t+4r_\ell c_\ell I_{0t}\bigg\}.
\label{eq:lepton-angle-projection}
\end{align}

The forward--backward rate difference at fixed $(q^2,s)$ is
\begin{equation}
\mathcal N_\ell(q^2,s)
\equiv
\left(\int_0^1-\int_{-1}^0\right)\dd c_\ell\,
\frac{\dd^3\Gamma}{\dd q^2\dd s\dd c_\ell}.
\label{eq:lepton-fb-numerator}
\end{equation}
The odd terms in Eq.~\eqref{eq:lepton-angle-projection} give
\begin{align}
\mathcal N_\ell(q^2,s)
=w(q^2,s)\bigg[
\frac{|\bar P_-|^2-|\bar P_+|^2}{4}
+\frac{m_\ell^2}{2q^2}
\operatorname{Re}(\bar P_t\bar P_0^*)+\frac{3m_\ell^2}{2q^2}
\operatorname{Re}(\bar S_t\bar S_0^*)
\bigg].
\label{eq:lepton-fb-helicity}
\end{align}
The first term measures the difference between the two transverse $P$-wave intensities. The remaining terms arise from longitudinal--timelike interference within each partial wave and are weighted by the lepton mass. Normalizing Eq.~\eqref{eq:lepton-fb-helicity} to the rate in Eq.~\eqref{eq:theory-angle-integrated} gives the local lepton asymmetry,
\begin{equation}
A_{\rm FB}^{\ell}(q^2,s)
=\frac{\mathcal N_\ell(q^2,s)}
{\dd^2\Gamma/(\dd q^2\dd s)}.\label{eq:lepton-fb-local}
\end{equation}

For a pure $S$ wave, the local asymmetry becomes
\begin{equation}
 A_{\rm FB,S}^{\ell}(q^2,s)=
 \frac{3r_\ell\operatorname{Re}\rho_S}
      {2+r_\ell+3r_\ell|\rho_S|^2},
 \qquad \rho_S=\frac{S_t}{S_0}
 =\frac{m_D^2-s}{\sqrt{\lambda_D(q^2,s)}}\,
   \frac{\mathcal F_0(q^2,s)}{\mathcal F_1(q^2,s)}.
 \label{eq:pure-s-fb-ratio}
\end{equation}
In Eq.~\eqref{eq:kappa-cascade-matching}, the common line shape and
normalization cancel in $\mathcal F_0/\mathcal F_1$, leaving
$F_0^{D\kappa}/F_1^{D\kappa}$. In the massless pure-$P$-wave limit, the
asymmetry reduces to $3(|P_-|^2-|P_+|^2)/(4\sum_{\lambda=\pm,0}|P_\lambda|^2)$.

For a given $K\pi$ mass window $W$, the lepton forward--backward asymmetry at fixed $q^2$ reads
\begin{equation}
A_{\rm FB}^{\ell}(q^2;W)=\frac{\displaystyle
\int_{\sqrt{s}\in W}\dd s\,\mathcal N_\ell(q^2,s)}
{\displaystyle
\int_{\sqrt{s}\in W}\dd s\,
\frac{\dd^2\Gamma}{\dd q^2\dd s}},
\label{eq:lepton-fb-q2}
\end{equation}
where the integration is restricted to the kinematically allowed values of $s$. Integrating the numerator and denominator over $q^2$, we obtain
\begin{equation}
A_{\rm FB}^{\ell}(W)=\frac{\displaystyle
\int_{\sqrt{s}\in W}\dd s
\int_{m_\ell^2}^{(m_D-\sqrt{s})^2}\dd q^2\,
\mathcal N_\ell(q^2,s)}
{\displaystyle
\int_{\sqrt{s}\in W}\dd s
\int_{m_\ell^2}^{(m_D-\sqrt{s})^2}\dd q^2\,
\frac{\dd^2\Gamma}{\dd q^2\dd s}}.
\label{eq:lepton-fb-integrated}
\end{equation}
The projected lepton asymmetry is independent of the relative production
phase $\delta$, which cancels in the scalar product
$\bar S_t\bar S_0^*$.

In the massless-electron limit, only the transverse $P$-wave amplitudes contribute to the numerator in Eq.~\eqref{eq:lepton-fb-helicity}, while the $S$ wave contributes to the total rate. Consequently,
\begin{equation}
A_{\rm FB}^{e}(W)=\bigl[1-f_S^{e}(W)\bigr]A_{\rm FB,P}^{e}(W), \label{eq:electron-fb-dilution}
\end{equation}
where $A_{\rm FB,P}^{e}(W)$ is the pure-$P$-wave asymmetry. For the muon mode, the longitudinal--timelike interference contributes to both partial waves, leading to
\begin{equation}
A_{\rm FB}^{\mu}(W)=\bigl[1-f_S^\mu(W)\bigr]A_{\rm FB,P}^{\mu}(W)+f_S^\mu(W)A_{\rm FB,S}^{\mu}(W).
\label{eq:muon-fb-components}
\end{equation}
All partial-wave fractions and asymmetries are evaluated in the same kinematic region. The pure-$S$-wave muon asymmetry can thus be extracted as
\begin{equation}
A_{\rm FB,S}^{\mu} =\frac{A_{\rm FB}^{\mu}
-(1-f_S^\mu)A_{\rm FB,P}^{\mu}}{f_S^\mu}.
\label{eq:scalar-fb-extraction}
\end{equation}
The same subtraction applies to the second Legendre moment $\langle P_2(c_\ell)\rangle$, with $P_2(c)=(3c^2-1)/2$. The partial-wave fractions and moments can be determined simultaneously from a fit to the full angular distribution. At fixed $(q^2,s)$, Eq.~\eqref{eq:lepton-angle-projection} gives the pure-$S$-wave moment
\begin{equation}
M_{2,S}^{\ell}\equiv\left\langle P_2(c_\ell)\right\rangle_S
=-\frac{2(1-r_\ell)}{5(2+r_\ell+3r_\ell|\rho_S|^2)}.\label{eq:pure-s-second-moment}
\end{equation}
Combining this moment with Eq.~\eqref{eq:pure-s-fb-ratio}, we obtain
\begin{align}
\operatorname{Re}\rho_S&=-\frac{2(1-r_\ell)}{15r_\ell}
\frac{A_{\rm FB,S}^{\ell}}{M_{2,S}^{\ell}},
\nonumber\\
|\rho_S|^2&=\frac{-2(1-r_\ell)/(5M_{2,S}^{\ell})-(2+r_\ell)}{3r_\ell}.
\label{eq:scalar-moment-inversion}
\end{align}
For $0<r_\ell<1$ and $M_{2,S}^{\ell}\ne0$, the two observables determine the real part and modulus of $\rho_S$, up to the sign of its imaginary part. Even for real $\rho_S$, the forward--backward asymmetry alone admits a twofold ambiguity in general, owing to the quadratic dependence of the total rate on $\rho_S$. The scalar form-factor ratio is then obtained by removing the kinematic factor in Eq.~\eqref{eq:pure-s-fb-ratio}. For finite kinematic bins, the corresponding rate-weighted angular moments should be used in the fit.

Table~\ref{tab:lepton-afb} lists the integrated lepton forward--backward asymmetries obtained using the baseline Breit--Wigner denominator, with $m_e=0$ and $n_0=2$ for the muon mode. In the electron mode, the pure-$P$-wave asymmetry is approximately $19\%$ in all three mass regions, reflecting the dominance of $|\bar P_-|^2$ over $|\bar P_+|^2$ in Eq.~\eqref{eq:lepton-fb-helicity}. The inclusion of the $S$ wave reduces the full-range asymmetry to $14.14\%$ and $17.92\%$ for the two-quark and four-quark normalizations, respectively. In the low-mass window, the enhanced scalar fractions further reduce the asymmetries to $1.26\%$ and $5.16\%$, as follows from Eq.~\eqref{eq:electron-fb-dilution}. Around the $K^*(892)$ peak, the asymmetries remain close to the pure-$P$-wave value.

In the muon mode, the longitudinal--timelike interference contributes to the asymmetry in both partial waves. The adopted scalar form factors and common resonance phase yield $\operatorname{Re}(\bar S_t\bar S_0^*)>0$. For $n_0=2$, the full-range pure-$P$- and pure-$S$-wave asymmetries are $22.27\%$ and $7.91\%$, respectively. The enhanced $S$-wave contribution at low $K\pi$ masses drives the total asymmetry towards the pure-$S$-wave value.

Increasing $n_0$ enhances $F_0^{D\kappa}(q^2)$ at positive $q^2$ and hence the scalar contribution to the forward--backward numerator. As shown in Table~\ref{tab:lepton-afb-n0}, the sensitivity to $n_0$ is most pronounced in the low-mass window. As $n_0$ increases from 0 to 2, the asymmetry rises from $6.61\%$ to $7.50\%$ and from $9.97\%$ to $10.60\%$ for the two-quark and four-quark scenarios, respectively.

\begin{table}[htbp]
\centering
\caption{Integrated lepton forward--backward asymmetries in percent. The full kinematic range of $q^2$ is used within each $K\pi$ mass interval. The scalar form factor uses $n_0=2$. The last two columns correspond to $F_{\rm 2q}=0.82$ and $F_{\rm 4q}=0.36$.}\label{tab:lepton-afb}
\begin{tabular}{llrrrr}
\toprule
$m_{K\pi}$ range & Lepton
& $A_{\rm FB,P}^{\ell}$ & $A_{\rm FB,S}^{\ell}$
& $A_{\rm FB,2q}^{\ell}$ & $A_{\rm FB,4q}^{\ell}$\\
\midrule
Full range & $e$   & 19.15 & 0.00  & 14.14 & 17.92\\
           & $\mu$ & 22.27 & 7.91 & 18.42 & 21.32\\
$[0.80,1.00]\ {\rm GeV}$ & $e$
& 19.22 & 0.00 & 16.77 & 18.69\\
& $\mu$ & 22.32 & 8.55 & 20.51 & 21.93\\
$[0.65,0.75]\ {\rm GeV}$ & $e$
& 19.87 & 0.00 & 1.26 & 5.16\\
& $\mu$ & 22.66 & 6.50 & 7.50 & 10.60\\
\bottomrule
\end{tabular}
\end{table}

\begin{table}[htbp]
\centering
\caption{Muon forward--backward asymmetries in percent for the three scalar timelike shapes. The resonance parameters and scalar normalizations are fixed to those used in Table~\ref{tab:lepton-afb}.} \label{tab:lepton-afb-n0}
\begin{tabular}{lrrrr}
\toprule
$m_{K\pi}$ range & $n_0$
& $A_{\rm FB,S}^{\mu}$
& $A_{\rm FB,2q}^{\mu}$ & $A_{\rm FB,4q}^{\mu}$\\
\midrule
Full range & 0 & 7.00 & 18.27 & 21.29\\
           & 1 & 7.44 & 18.35 & 21.31\\
           & 2 & 7.91 & 18.42 & 21.32\\
$[0.80,1.00]\ {\rm GeV}$
& 0 & 7.68 & 20.45 & 21.91\\
& 1 & 8.11 & 20.48 & 21.92\\
& 2 & 8.55 & 20.51 & 21.93\\
$[0.65,0.75]\ {\rm GeV}$
& 0 & 5.52 & 6.61 & 9.97\\
& 1 & 5.98 & 7.03 & 10.28\\
& 2 & 6.50 & 7.50 & 10.60\\
\bottomrule
\end{tabular}
\end{table}

For comparison with the BESIII measurements, we restrict the $K\pi$ invariant mass to $0.80<m_{K\pi}<1.00\,\mathrm{GeV}$ and adopt the experimental lepton-angle convention, in which the polar axis is reversed with respect to ours. The pure-$P$-wave asymmetries are then $-19.22\%$ and $-22.32\%$ for the electron and muon modes, respectively. Including the $S$ wave in the BESIII-normalized baseline gives $-18.72\%$ and $-21.95\%$, in agreement with the measured $CP$-averaged asymmetries $\langle S_6\rangle_e=(-18.7\pm1.4\pm0.6)\%$ and $\langle S_6\rangle_\mu=(-23.4\pm2.3\pm0.3)\%$ in the $K_S^0\pi^0$ channel \cite{BESIII2025Dplus}. The experimental asymmetries are obtained from efficiency-corrected forward--backward rate differences, including both partial waves. We use isospin symmetry to compare the
two charge channels, omitting the effects of charge-dependent masses
and differences in the partial-wave parametrizations.

Using the normalization in Eq.~\eqref{eq:besiii-rate-normalization}, we examine the model dependence of the low-mass observables. For the $P$ wave, we replace the vertex factor $2p(s)$ with $2p(s)B(s)$ while keeping the running width unchanged. We also consider the shifted scalar denominator and an alternative off-shell prescription in which $V$, $A_1$, and $A_2$ retain their on-shell forms, with $A_0(0,s)=A_3(0,s)$ imposed at each $s$. All prescriptions, including the LASS-based parametrization in Eq.~\eqref{eq:lass-production}, are normalized to the same integrated electron partial-wave rates. Table~\ref{tab:besiii-low-window} lists the resulting electron $S$-wave fractions and muon asymmetries in the low-mass window. The LASS-based line shape reduces $f_S^e(W)$ from $72.92\%$ to $59.99\%$ by redistributing the scalar strength towards higher invariant masses, while the modified $P$-wave vertex affects the scalar fraction through the vector tail. The corresponding mass dependence of the $S$--$P$ interference is shown in Fig.~\ref{fig:kaon-mass-phase}.

\begin{table}[htbp]
\centering
\caption{{BESIII-normalized results in $0.65<m_{K\pi}<0.75\,\mathrm{GeV}$. The error on $f_S^e$ propagates the measured full-range scalar fraction.}}\label{tab:besiii-low-window}
\setlength{\tabcolsep}{4pt}
\begin{tabular}{lrrrrrrr}
\toprule
& & & & & \multicolumn{3}{c}{$A_{\rm FB}^{\mu}$ [\%]}\\
Model & $\xi_P$ & $F_{\rm eff}$ & $\eta_S$ [$\mathrm{GeV}^{-1}$]
 & $f_S^e$ [\%] & $n_0=0$ & $n_0=1$ & $n_0=2$\\
\midrule
Baseline & 0.8968 & 0.3138 & -- & $72.92\pm0.99$ & 10.16 & 10.46 & 10.78\\
$P$-wave vertex with $B(s)$ & 0.8973 & 0.3138 & -- & $64.75\pm1.14$ & 11.56 & 11.82 & 12.08\\
Shifted scalar denominator & 0.8968 & 0.3133 & -- & $74.35\pm0.95$ & 9.92 & 10.23 & 10.56\\
On-shell $V,A_1,A_2$ & 0.8950 & 0.3138 & -- & $76.09\pm0.91$ & 10.39 & 10.70 & 11.03\\
LASS-based production & 0.8968 & -- & 3.1978 & $59.99\pm1.20$ & 12.39 & 12.62 & 12.86\\
\bottomrule
\end{tabular}
\end{table}

\begin{figure}[htbp]
\centering
\includegraphics[width=0.80\textwidth]{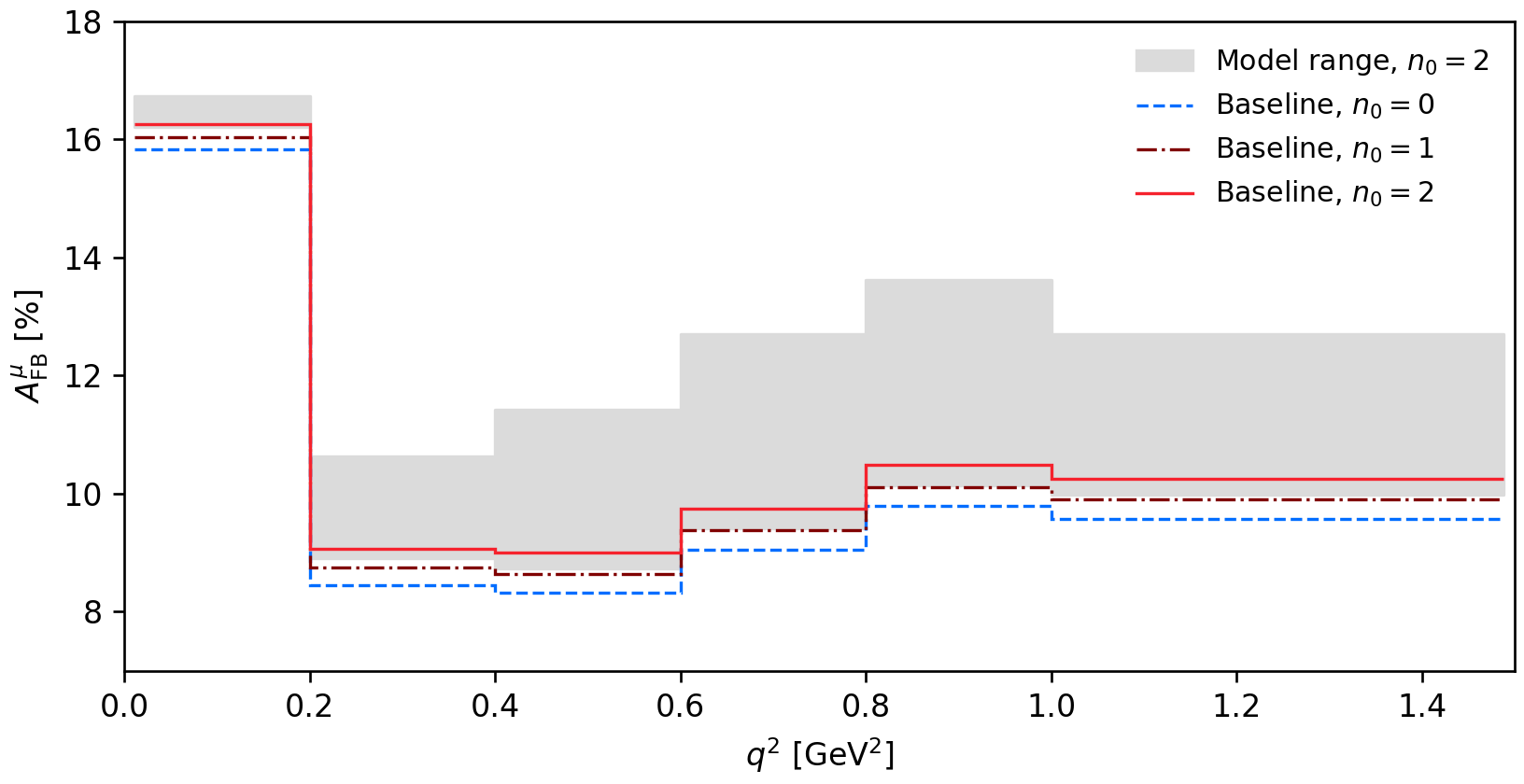}
\caption{{Bin-integrated muon asymmetry in $0.65<m_{K\pi}<0.75\,\mathrm{GeV}$. The steps show the three baseline timelike shapes. The shaded region spans the five prescriptions at $n_0=2$ and represents their model variation. The final bin includes the kinematic limit at each $m_{K\pi}$.}} \label{fig:muon-q2-asymmetry}
\end{figure}

Figure~\ref{fig:muon-q2-asymmetry} and Table~\ref{tab:besiii-low-q2} give
the asymmetry in $q^2$ bins within the low-mass window. Changing $n_0$ from
0 to 2 shifts the baseline asymmetry by $0.4$--$0.7$ percentage points per
bin. In $0.60<q^2<1.00\,\mathrm{GeV}^2$, the modified $P$-wave vertex
and the LASS-based scalar line shape each shift it by more than one
percentage point.

\begin{table}[htbp]
\centering
\caption{{BESIII-normalized muon forward--backward asymmetries in percent for $0.65<m_{K\pi}<0.75\,\mathrm{GeV}$. The final bin ends at $q^2_{\rm max}(s)=(m_D-\sqrt{s})^2$.}}\label{tab:besiii-low-q2}
\begin{tabular}{lrrrrrrr}
\toprule
& \multicolumn{3}{c}{Baseline}
& \multicolumn{4}{c}{Variations, $n_0=2$}\\
$q^2$ bin [$\mathrm{GeV}^2$] & $n_0=0$ & $n_0=1$ & $n_0=2$
& Vertex $B(s)$ & Shifted $S$ & On-shell FFs & LASS\\
\midrule
$[m_\mu^2,0.20]$ & 15.83 & 16.04 & 16.26 & 16.55 & 16.21 & 16.33 & 16.74\\
$[0.20,0.40]$ & 8.44 & 8.75 & 9.07 & 10.04 & 8.90 & 9.23 & 10.63\\
$[0.40,0.60]$ & 8.33 & 8.64 & 8.99 & 10.51 & 8.73 & 9.22 & 11.42\\
$[0.60,0.80]$ & 9.05 & 9.37 & 9.74 & 11.60 & 9.41 & 10.04 & 12.70\\
$[0.80,1.00]$ & 9.79 & 10.11 & 10.49 & 12.48 & 10.14 & 10.87 & 13.62\\
$[1.00,q^2_{\rm max}(s)]$ & 9.58 & 9.90 & 10.25 & 11.85 & 9.98 & 10.76 & 12.70\\
\bottomrule
\end{tabular}
\end{table}

To estimate the uncertainty from the experimental normalization, we define $a_L=\Gamma_L(W)/\Gamma_L$ as the fraction of the electron rate of partial wave $L$ within the low-mass window. The scalar fraction after normalization is $f_S^e(W)=a_S f_S^{e,\mathrm{exp}}/[a_S f_S^{e,\mathrm{exp}}+a_P(1-f_S^{e,\mathrm{exp}})]$, with the derivative $\partial f_S^e(W)/\partial f_S^{e,\mathrm{exp}} =f_S^e(W)[1-f_S^e(W)]/[f_S^{e,\mathrm{exp}}(1-f_S^{e,\mathrm{exp}})]$. The uncertainties in Table~\ref{tab:besiii-low-window} are obtained by adding the statistical and systematic errors of $f_S^{e,\mathrm{exp}}$ in quadrature \cite{BESIII2016}, while the overall rate normalization cancels. For the four correlated variations of the CLF wave-function parameters in Ref.~\cite{Verma2012}, renormalizing the partial-wave rates in each case yields $f_S^e(W)=72.85\%$--$72.99\%$ and $A_{\rm FB}^{\mu}(W)=10.76\%$--$10.80\%$ for $n_0=2$.

\section{Summary}
\label{sec:summary}
We have derived the five-dimensional distribution for $D^+\to K^-\pi^+\ell^+\nu_\ell$ with coherent $S$ and $P$ waves, retaining the charged-lepton mass and the timelike amplitudes. Near threshold, the $S$- and $P$-wave mass spectra scale as $p(s)$ and $p^3(s)$, respectively, increasing the scalar fraction at low $K\pi$ masses. Using the BESIII electron partial-wave rates to fix the normalizations \cite{BESIII2016}, we obtain an $S$-wave fraction of $60\%$--$76\%$ in $0.65<m_{K\pi}<0.75\,\mathrm{GeV}$ for the prescriptions considered. The kaon forward--backward asymmetry measures the real part of the $S$--$P$ interference relative to the rate as a function of $m_{K\pi}$.

At fixed $(q^2,s)$, the forward--backward asymmetry and the second Legendre moment of the pure $S$ wave determine the real part and modulus of $S_t/S_0$. The common scalar line shape cancels in these moments. In the BESIII-normalized baseline, varying $n_0$ from 0 to 2 shifts the integrated low-mass muon asymmetry by $0.62$ percentage points. For $N$ signal events and ideal forward--backward counting, the variance is $(1-A_{\rm FB}^2)/N$. Resolving this shift at $3\sigma$ would require about $2.3\times10^5$ events in the window. Changes in the partial-wave mass spectra can give larger shifts. A joint BESIII fit could use the electron mass spectrum and kaon angles to constrain the partial waves, and the muon lepton angles to constrain the scalar timelike amplitude
\cite{BESIII2025Dplus}.

\section*{Acknowledgments}
This work is supported in part by the National Science Foundation of China under the Grants No.12375089 and 12435004, and the Natural Science Foundation of Shandong province under the Grant No. ZR2022ZD26.

\bibliographystyle{unsrt}
\bibliography{manusript}

\end{document}